\documentclass[aps,prx,reprint,superscriptaddress
]{revtex4-2}
\usepackage{amsmath}
\usepackage{xcolor}
\usepackage{tikz}
\usepackage{pgfplots}
\pgfplotsset{compat=newest}
\usetikzlibrary{arrows.meta, positioning, calc, fit, backgrounds}
\usepackage{hyperref}
\usepackage{xurl}
\usepackage{cleveref}
\usepackage{graphicx}
\usepackage{orcidlink}
\usepackage{booktabs}
\usepackage{tabularx} 
\usepackage{array}

\usepackage{fontspec}
\usepackage{booktabs}
\usepackage[para,flushleft]{threeparttable}
\usepackage{array}
\usepackage{xcolor}
\usepackage{colortbl}
\usepackage{xspace}

\newcommand{\fitmeta}[3]{\multicolumn{4}{@{}l}{\footnotesize\itshape $\Delta E_0$ #1 eV $\cdot$ wF #2\% $\cdot$ #3 var.}}
\newcommand{\grouphrule}{\midrule[0.4pt]}
\newcommand{\negval}{\llap{$-$}}
\newcommand{\exafspak}{\texttt{EXAFSPAK}\xspace}

\begin{document}


\title{Operator Learning Method for Predicting Extended X-Ray Absorption Fine Structure from Truncated X-Ray Absorption Spectra}



\author{Vicky G. Haney\orcidlink{0000-0002-7517-9143}}
\affiliation{Department of Mathematics and Statistics, Portland State University, Portland, OR, USA}
\affiliation{Pacific Northwest National Laboratory, Richland, WA, USA}

\author{Christopher Ohmer\orcidlink{0000-0002-7357-2611}}
\affiliation{Stanford Synchrotron Radiation Lightsource, SLAC National Accelerator Laboratory, Menlo Park, CA, USA}

\author{Giselle Miralles\orcidlink{0009-0007-9891-5776}}
\affiliation{Pacific Northwest National Laboratory, Richland, WA, USA}

\author{Samantha Tetef\orcidlink{0000-0003-3098-8198}}
\affiliation{Stanford Synchrotron Radiation Lightsource, SLAC National Accelerator Laboratory, Menlo Park, CA, USA}

\author{Joshua Kas\orcidlink{0000-0002-6103-0356}}
\affiliation{Stanford Synchrotron Radiation Lightsource, SLAC National Accelerator Laboratory, Menlo Park, CA, USA}
\affiliation{University of Washington, Seattle, WA, USA}

\author{Ritimukta Sarangi\orcidlink{0000-0002-2764-2279}}
\email{ritis@slac.stanford.edu}
\affiliation{Stanford Synchrotron Radiation Lightsource, SLAC National Accelerator Laboratory, Menlo Park, CA, USA}

\author{Amanda A. Howard\orcidlink{0000-0002-6411-6198}}
\email{amanda.howard@pnnl.gov}
\affiliation{Pacific Northwest National Laboratory, Richland, WA, USA}

\author{Kate Everling\orcidlink{0009-0005-8398-8273}}
\affiliation{Pacific Northwest National Laboratory, Richland, WA, USA}
\affiliation{University of Washington, Seattle, WA, USA}

\author{Jan Strube\orcidlink{0000-0001-7470-9301}}
\email{jan.strube@pnnl.gov}
\altaffiliation{Corresponding Author}
\affiliation{Pacific Northwest National Laboratory, Richland, WA, USA}
\affiliation{Institute for Fundamental Science, University of Oregon, Eugene, OR, USA}

\author{Panos Stinis\orcidlink{0000-0002-9928-5637}}
\email{panos.stinis@pnnl.gov}
\affiliation{Pacific Northwest National Laboratory, Richland, WA, USA}
\affiliation{University of Washington, Seattle, WA, USA}


\date{\today}

\begin{abstract}
X-ray absorption spectroscopy provides direct, atomic-level insight into metalloenzyme active sites in solution, revealing oxidation states, atom identities, and metal-proximal distances that powerfully complement existing crystallographic analysis. However, the acquisition of X-ray absorption spectra is a time-consuming process that prevents high-throughput experimentation and limits the exploration of candidate molecules. To address this bottleneck, we developed a modified Deep Operator Network architecture designed to predict \textbf{full} extended X-ray absorption fine structure features directly from \textbf{shorter} experimental X-ray absorption spectra collected from biological specimens at the Stanford Synchrotron Radiation Lightsource. Trained on only 506 spectra, the model successfully reconstructs both the high-frequency scattering oscillations and the corresponding physical coordination shell structures across six different transition metals, and demonstrates ability to generalize to unseen configurations.
\end{abstract}


\maketitle

\section{Introduction}


Metalloproteins comprise more than 40 percent of the proteome~\cite{10.1093.nar.gks1063,10.1093.nar.gkx989,andreini_metal_macie_2009,waldron_metalloproteins_2009} and are critical drug targets due to their metal-mediated catalysis and ligand binding. Metalloenzymes use protein-bound transition-metal cofactors to catalyze chemistry that is, in many cases, inaccessible to organic functional groups alone, including dioxygen activation and insertion, multi-electron redox catalysis, controlled radical generation, and hydrolysis at physiological pH \cite{Ragsdale2012,Wongnate2016, Mock1996, Guengerich2024}. Thus, metalloenzymes that use these metallocenters are crucial to human biology and act as potent pharmacological targets. Disease-driving enzymes are disproportionately metal-dependent \cite{Haidar2023}, including in oncology (matrix metalloproteinases, histone deactylases, cytochrome P450s) \cite{CabralPacheco2020, Guengerich2024,Lombardi2011}, infectious disease (dihydropteroate synthases, viral RNA-dependent RNA polymerases, serine and metallo-$\beta$-lactamases) \cite{Ramaswamy2022, Fomda2014, Hampele1997}, and cardiovascular and metabolic disease (soluble guanylate cyclase, angiotensis-converting enzyme) \cite{Stasch2011,Wong2016}.  Probing these critical active sites in solution relies on X-ray absorption spectroscopy (XAS). By measuring metal--ligand distances and identifying local atoms in solution, XAS provides critical structural context that complements crystallographic models. Extended X-ray absorption fine structure (EXAFS) is a sensitive technique capable of mapping the active sites of metalloproteins. However, high-resolution EXAFS spectra require long dwell times, owing to the rapidly decreasing signal-to-noise ratio at higher energies, inhibiting high-throughput development. Combining EXAFS and machine learning (ML) in tandem presents an opportunity to advance the methodology to decrease experimental time and thus increase data acquisition.

Several groups have focused on using ML to speed up the interpretation and fitting of molecular structures to EXAFS spectra~\cite{PhysRevLett.120.225502, MARCELLA2025116145, Jeong2025, JEONG20261, timoshenko2017supervised, penfold2024machinelearning, terry2021analysis_genetic_alg, Martini2021}, yet comparatively little work has targeted the acceleration of the experimental acquisition itself \cite{Tetef_nano-XANES, du2025demonstration_AI-driven, cakir2024machine_GE-XANES, quinn2024optimal_PCA}. However, the development of ML techniques is hampered by the lack of large, curated experimental datasets \cite{tegegne2026accelerating}. Research in scientific ML \cite{karniadakis2021physics} addresses this issue by augmenting learning from data with scientific constraints. These concepts have led to the development of Deep Operator Networks (DeepONets)~\cite{deepONet2021}, an architecture inspired by the universal approximation theorem for nonlinear operators. Recently, Prange et al.~\cite{Prange202501} demonstrated success in employing this architecture to predict EXAFS spectra from X-ray absorption near-edge structure (XANES) input using synthetic structures of Cu incorporated in hematite. However, the application to experimental data is considerably more challenging due to the scarcity of curated train samples, presence of noise, and sample heterogeneity. In this work, we extended the DeepONet architecture in \cite{Prange202501} to successfully predict relevant features in EXAFS spectra from experimental data encompassing a range of elements, thus addressing a nontrivial challenge.

This paper is structured as follows: Section~\ref{sec:ExpData} describes the experimental data samples used for training. Section~\ref{sec:networkArchitecture} gives an overview of the ML architecture and training strategy. Section~\ref{sec:results} describes our results and ablation studies, and covers model training on absorption spectra. Section~\ref{sec:summaryConclusions} summarizes our work and describes its impact for accelerating experimental acquisition of X-ray absorption spectra. Section~\ref{sec:data_avail} refers to software and data availability.

\section{Train data and data preparation}
\label{sec:ExpData}

We used 564 XAS spectra of biological molecules or biomimetics taken at the Stanford Synchrotron Radiation Lightsource (SSRL), divided into test and train sets. The samples used in this study span a diverse range of metalloproteins, acquired over 10 years of experimentation at the SSRL. The structural variability across these broad classes provides a robust foundation for evaluating network generalization: The samples include metalloproteins containing first-row transition metals Mn, Fe, Co, Ni, Cu, and Zn with varying coordination numbers and geometries. We note that the highly diverse experimental dataset is significantly more difficult to model than simulated spectra with identical scattering centers used in prior work
~\cite{Prange202501}.

\subsection{Data Preparation Pipeline}\label{sec:data_pipeline}

The train dataset comprises spectra from different experiments at the SSRL acquired over the past 10 years of operation. Data are the energy scan points $E$ (eV) and corresponding signal intensities $\mu(E)$ after pre-edge background subtraction and edge normalization. Additionally, the data set includes the $k^3$-weighted EXAFS, $k^3 \chi(k)$, which is taken after the subtraction of the post-edge spline to isolate the fine-structure oscillations from the atomic background response~\cite{10.2138.rmg.2014.78.2}, defined as $\chi(E) = \frac{\mu(E)-\mu_0(E)}{\Delta \mu(E_0)}$, where $\mu_0(E)$ is the atomic background and $E_0$ is the absorption edge energy.
The relationship between the original experimental energy coordinate $E$ and the photoelectron wave number $k$ is defined by the physical relation
$k = \sqrt{\frac{2\mathrm{m_e}(E - E_0)}{\hbar^2}}$, 
where $\mathrm{m_e}$ is the electron rest mass and $\hbar$ is the reduced Planck constant. 
Non-physical artifacts were removed via pre-processing, following the method in Appendix~\ref{App:data_preparation}.

\subsection{Dataset Partitioning}\label{sec:dataset_partitioning}
To rigorously evaluate the model's performance and generalization capabilities, the processed spectra were partitioned into train and test sets. The dataset comprised spectra centered around six transition metals: Fe, Cu, Ni, Mn, Co, and Zn. The total number of spectra for each metal center used in training the DeepONet is listed in Table~\ref{tab:spectraForTrainTest}. The dataset was partitioned using a stratified split via \texttt{scikit-learn} to ensure that the relative elemental distributions remained consistent across the data splits. This strategy yielded a train set of 506 samples and an independent test set of 58 samples. 

\begin{table}
    \caption{\label{tab:spectraForTrainTest}%
    Composition of the experimental dataset used for train and test, categorized by central transition metal center and pure metal reference foil absorption energy ($E_{\text{ref}}$).}
    \centering
    \begin{ruledtabular}
    \begin{tabular}{lcccc}
        Metal & $E_{\text{ref}}$ & Total  & Train & Test \\
        \midrule
        Mn   & 6539.0 & 50  & 45  & 5   \\
        Co   & 7709.5 & 77  & 69  & 8   \\
        Fe   &7111.3 & 178 & 160 & 18  \\
        Ni   &8331.6  & 121    & 109 & 12  \\
        Cu   &8980.3 & 113   & 102  & 11    \\
        Zn   & 9660.7 & 25   & 21  & 4  \\
        \midrule
        Total & -   &564  & 506 & 58  \\
    \end{tabular}
    \end{ruledtabular}
\end{table}

\section{Network Architecture}
\label{sec:networkArchitecture}
Each X-ray absorption spectrum $\mu(E)$ forms a continuous profile that is traditionally divided into two regions: the lower-energy XANES and the higher-energy EXAFS. The lower-energy region reflects electronic transitions and local geometry, while the higher-energy EXAFS region contains information regarding local coordination numbers and atomic bond distances. Our objective is to evaluate the DeepONet's ability to reconstruct the full EXAFS spectrum from a truncated input signal. Starting from fully preprocessed (splined, background-subtracted, and $k^3$-weighted) EXAFS spectra, we varied the upper truncation cutoff. This allowed us to determine how much spectral range the network requires to accurately learn and recover the complete non-linear EXAFS signal.

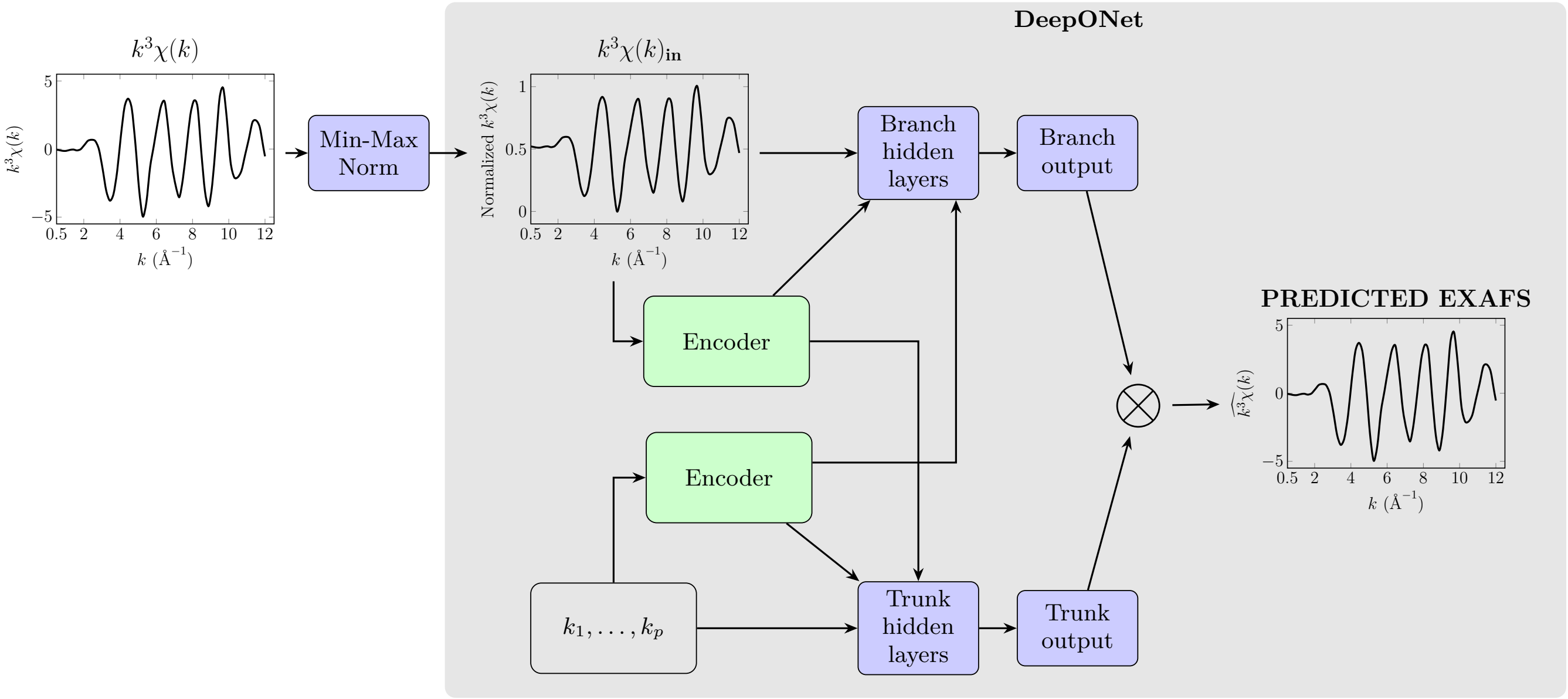
\begin{figure*}
    \centering
    \resizebox{\textwidth}{!}{
    \begin{tikzpicture}[
      node distance=1.3cm and 1.6cm,
      box/.style={draw, rounded corners=4pt, minimum width=2.2cm, minimum height=1.2cm, align=center},
      smallbox/.style={draw, rounded corners=3pt, minimum width=1.6cm, minimum height=1cm, align=center},
      arrow/.style={-{Stealth[length=5pt,width=4pt]}, line width=0.7pt},
      circ/.style={circle, draw, thick, minimum size=0.6cm}
      ]
    

    \node (rawplot) at (-10, -1.5) {
        \begin{tikzpicture}[scale=0.45]
          \begin{axis}[title={\textbf{$k^3 \chi(k)$}},  label style={font=\Large}, ticklabel style={font=\Large}, title style={font=\huge},
            xlabel={$k$ ($\text{\AA}^{-1}$)}, ylabel={$k^3\chi(k)$},
            xtick={0.5, 2,4,6,8,10,12},
            xmin=0.5, xmax=12.5, ymin=-5.5, ymax=5.5,
            width=8cm, height=6cm, thick]
            \addplot[smooth, black, ultra thick] table[row sep=\\] {
              x  y \\
              0.500 -0.044 \\ 0.615 -0.073 \\ 0.730 -0.105 \\ 0.845 -0.132 \\
              1.018 -0.136 \\ 1.220 -0.068 \\ 1.422 -0.036 \\ 1.624 -0.100 \\
              1.825 -0.017 \\ 2.027 0.287   \\ 2.229 0.608  \\ 2.431 0.681  \\
              2.632 0.593  \\ 2.834 -0.015 \\ 3.036 -1.427 \\ 3.238 -3.055 \\
              3.439 -3.790 \\ 3.641 -3.302 \\ 3.843 -1.625 \\ 4.045 0.942  \\
              4.246 3.071  \\ 4.448 3.698  \\ 4.650 2.956  \\ 4.852 0.326  \\
              5.053 -2.971 \\ 5.255 -4.953 \\ 5.457 -3.883 \\ 5.659 -1.335 \\
              5.860 0.209  \\ 6.062 1.810  \\ 6.264 3.169  \\ 6.466 3.466  \\
              6.667 1.420  \\ 6.869 -1.213 \\ 7.071 -2.692 \\ 7.273 -3.531 \\
              7.474 -2.140 \\ 7.676 0.157  \\ 7.878 2.487  \\ 8.080 3.554  \\
              8.281 3.063  \\ 8.483 -0.205 \\ 8.685 -3.084 \\ 8.887 -4.195 \\
              9.088 -2.615 \\ 9.290 0.506  \\ 9.492 3.742  \\ 9.694 4.471  \\
              9.895 2.195  \\ 10.097 -0.940 \\ 10.299 -2.068 \\ 10.501 -2.066 \\
              10.703 -1.581 \\ 10.904 -0.416 \\ 11.106 0.734  \\ 11.308 1.972  \\
              11.510 2.099  \\ 11.711 1.606  \\ 11.913 0.081  \\ 12.000 -0.536 \\
            };
          \end{axis}
        \end{tikzpicture}
    };

\node (plot) at (-3.7, -1.5) {
    \begin{tikzpicture}[scale=0.45]
      \begin{axis}[title={\textbf{$k^3 \chi(k)_{\text{in}}$}}, title style={font=\huge},
        xlabel={$k$ ($\text{\AA}^{-1}$)}, ylabel={Normalized $k^3\chi(k)$},
        label style={font=\Large},ticklabel style={font=\Large},
        xtick={0.5, 2,4,6,8,10,12},
        xmin=0.5, xmax=12.5, ymin=-0.1, ymax=1.1,
        width=8cm, height=6cm, thick]
        
        \addplot[smooth, black, ultra thick] table[
            row sep=\\, 
            y expr={(\thisrow{y} - (-4.953)) / (4.471 - (-4.953))}
        ] {
          x  y \\
          0.500 -0.044 \\ 0.615 -0.073 \\ 0.730 -0.105 \\ 0.845 -0.132 \\
          1.018 -0.136 \\ 1.220 -0.068 \\ 1.422 -0.036 \\ 1.624 -0.100 \\
          1.825 -0.017 \\ 2.027 0.287  \\ 2.229 0.608  \\ 2.431 0.681  \\
          2.632 0.593  \\ 2.834 -0.015 \\ 3.036 -1.427 \\ 3.238 -3.055 \\
          3.439 -3.790 \\ 3.641 -3.302 \\ 3.843 -1.625 \\ 4.045 0.942  \\
          4.246 3.071  \\ 4.448 3.698  \\ 4.650 2.956  \\ 4.852 0.326  \\
          5.053 -2.971 \\ 5.255 -4.953 \\ 5.457 -3.883 \\ 5.659 -1.335 \\
          5.860 0.209  \\ 6.062 1.810  \\ 6.264 3.169  \\ 6.466 3.466  \\
          6.667 1.420  \\ 6.869 -1.213 \\ 7.071 -2.692 \\ 7.273 -3.531 \\
          7.474 -2.140 \\ 7.676 0.157  \\ 7.878 2.487  \\ 8.080 3.554  \\
          8.281 3.063  \\ 8.483 -0.205 \\ 8.685 -3.084 \\ 8.887 -4.195 \\
          9.088 -2.615 \\ 9.290 0.506  \\ 9.492 3.742  \\ 9.694 4.471  \\
          9.895 2.195  \\ 10.097 -0.940 \\ 10.299 -2.068 \\ 10.501 -2.066 \\
          10.703 -1.581 \\ 10.904 -0.416 \\ 11.106 0.734  \\ 11.308 1.972  \\
          11.510 2.099  \\ 11.711 1.606  \\ 11.913 0.081  \\ 12.000 -0.536 \\
        };
      \end{axis}            
    \end{tikzpicture}
};
        
    \node[smallbox, fill=blue!20, right=.3cm of rawplot] (scale) {Min-Max\\Norm};
    \node[box, below=4cm of plot] (kdom) {$k_1, \dots, k_p$}; 
    \node[smallbox, fill=blue!20, right=1.3cm of plot] (branch2) {Branch \\ hidden \\layers};
\node[smallbox, fill=blue!20] (trunk2) at (branch2 |- kdom) {Trunk \\ hidden \\layers};
    \node[smallbox, fill=blue!20, right=.5cm of branch2] (bout) {Branch \\ output};
    \node[smallbox, fill=blue!20, right=.5cm of trunk2] (tout) {Trunk \\ output};
    
    \node[yshift=-0.2cm] (mul2) at ($(bout.east)!0.5!(tout.east)$) {\Huge $\otimes$};
    
    \node (exafs2) at (6.5, -4.8) {
        \begin{tikzpicture}[scale=0.45]
          \begin{axis}[title={\textbf{PREDICTED EXAFS}}, title style={font=\huge}, label style={font=\Large}, ticklabel style={font=\Large},
            xlabel={$k$ ($\text{\AA}^{-1}$)}, ylabel={$\widehat{k^3\chi}(k)$},
            xtick={0.5, 2,4,6,8,10,12},
            xmin=0.5, xmax=12.5, ymin=-5.5, ymax=5.5,
            width=8cm, height=6cm, thick]
            \addplot[smooth, black, ultra thick] table[row sep=\\] {
              x  y \\
              0.500 -0.044 \\ 0.615 -0.073 \\ 0.730 -0.105 \\ 0.845 -0.132 \\
              1.018 -0.136 \\ 1.220 -0.068 \\ 1.422 -0.036 \\ 1.624 -0.100 \\
              1.825 -0.017 \\ 2.027 0.287   \\ 2.229 0.608  \\ 2.431 0.681  \\
              2.632 0.593  \\ 2.834 -0.015 \\ 3.036 -1.427 \\ 3.238 -3.055 \\
              3.439 -3.790 \\ 3.641 -3.302 \\ 3.843 -1.625 \\ 4.045 0.942  \\
              4.246 3.071  \\ 4.448 3.698  \\ 4.650 2.956  \\ 4.852 0.326  \\
              5.053 -2.971 \\ 5.255 -4.953 \\ 5.457 -3.883 \\ 5.659 -1.335 \\
              5.860 0.209  \\ 6.062 1.810  \\ 6.264 3.169  \\ 6.466 3.466  \\
              6.667 1.420  \\ 6.869 -1.213 \\ 7.071 -2.692 \\ 7.273 -3.531 \\
              7.474 -2.140 \\ 7.676 0.157  \\ 7.878 2.487  \\ 8.080 3.554  \\
              8.281 3.063  \\ 8.483 -0.205 \\ 8.685 -3.084 \\ 8.887 -4.195 \\
              9.088 -2.615 \\ 9.290 0.506  \\ 9.492 3.742  \\ 9.694 4.471  \\
              9.895 2.195  \\ 10.097 -0.940 \\ 10.299 -2.068 \\ 10.501 -2.066 \\
              10.703 -1.581 \\ 10.904 -0.416 \\ 11.106 0.734  \\ 11.308 1.972  \\
              11.510 2.099  \\ 11.711 1.606  \\ 11.913 0.081  \\ 12.000 -0.536 \\
            };
          \end{axis}
        \end{tikzpicture}
    };
    
    \node[box, fill=green!20] (encoder_u) at ($(plot.east)!0.2!(branch2.west)+(-0.7,-2.5)$) {Encoder};
    \node[box, fill=green!20] (encoder_y) at ($(kdom.east)!0.2!(trunk2.west)+(0,2.0)$) {Encoder};
    
    \draw[arrow] (encoder_u.east) -- ++(.5,0) -| (trunk2.north);
    \draw[arrow] ([yshift=0.2cm]encoder_y.east) -- ++(.9,0) -| ([xshift=.5cm]branch2.south);
    
    \draw[arrow] (rawplot) -- (scale);
    \draw[arrow] (scale) -- (plot);
    \draw[arrow] (plot) |- (encoder_u.west);
    \draw[arrow] (kdom) |- (encoder_y);
    \draw[arrow] (encoder_u) -- (branch2);
    \draw[arrow] (encoder_y) -- (trunk2);
    \draw[arrow] (plot) -- (branch2);
    \draw[arrow] (kdom) -- (trunk2);
    \draw[arrow] (branch2) -- (bout);
    \draw[arrow] (trunk2) -- (tout);
    \draw[arrow] (bout) -- (mul2);
    \draw[arrow] (tout) -- (mul2);
    \draw[arrow] (mul2) -- (exafs2);
    
    
    \begin{scope}[on background layer]
    
    \node[fill=gray!20, rounded corners, fit=(plot) (kdom) (branch2) (trunk2) (bout) (tout) (mul2) (exafs2) (encoder_u) (encoder_y), inner sep=0.3cm, label={[anchor=north west] {\textbf{DeepONet}}}] {};
    \end{scope}
    
    \end{tikzpicture}
    }
    \caption{Schematic of a modified DeepONet framework. Preprocessed, min-max normalized $k^3 \chi(k)$ spectra are input to the branch network, while the evaluation grid ($k_1, \dots, k_p$) is input to the trunk network. Both pathways utilize encoder modules integrated with their respective hidden layers to enhance feature extraction. The final EXAFS prediction is generated by combining the branch and trunk outputs via an inner product.}
    \label{fig:exafs2exafsArchitecture}
\end{figure*}

We adapted a modified DeepONet architecture \cite{wang2022improved}, building on earlier work by Prange et al.~\cite{Prange202501}, to predict $k$-space EXAFS target spectra directly from $k$-space EXAFS truncated inputs (see Figure~\ref{fig:exafs2exafsArchitecture}). This architecture consists of two deep multilayer perceptrons (MLPs) called the branch and trunk networks. Modified DeepONets introduce two encoders, and the branch and trunk networks are connected in a linear combination with the encoder layers at each hidden layer.

To feed our data into this dual-network architecture, the truncated and full $k$-space EXAFS regions are treated as separate structural components that map directly to specific inputs to the network or used in the loss function. The normalized and truncated spectrum is the model input for the branch network. Concurrently, $k$ grids act as coordinate inputs for the trunk network, defining the precise locations where the space is evaluated. These dual inputs map to the target variables, where the $k$-space EXAFS serves as the ground truth evaluated by the network loss function during optimization. In many cases, the most interesting physics comes from first shell behavior of the Fourier transform into $R$-space, the space of the radial distance from the scattering center. Thus, a loss function that prioritizes that region is beneficial. To achieve this, in addition to using $k^3\chi(k)$, we added $R$-space transformations in a dual-domain loss function with constraints inspired by physics.

Let $k^3 \chi_{\text{in}}^{(m)}$ denote the input spectrum for a given sample $m$ and $\Theta$ denote the complete set of learnable parameters, comprising all weights and biases. Specifically, this includes the parameters of the hidden and output layers within the branch and trunk networks, as well as those of the dedicated input encoders. For convenience, let $y =k^3 \chi$ for the experimental ground truth data, and the output of the DeepONet is a prediction of the signal $\widehat{y}^{(m)}$ evaluated at the coordinate provided to the trunk network:
\begin{equation}
   \widehat{y}^{(m)}(k)= \mathcal{N}\mathcal{N}(k^3 \chi_{\text{in}}^{(m)},k; \Theta).
\end{equation}

The total loss function $\mathcal{L}(\Theta)$ is calculated as a sum of two terms.  The first term is the mean squared error (MSE) of the predicted $k$-space EXAFS. The second is the MSE of its $R$-space transform evaluated on both the real ($\mathcal{R}$) and imaginary ($\mathcal{I}$) components for low $R$. The equation is provided in Equation \ref{eq:loss_func}:
\begin{widetext}
\begin{equation}\label{eq:loss_func}
\begin{aligned}
\mathcal{L}(\Theta) =& \frac{1}{\eta_{\text{b}} \eta_{\text{p}}} \sum_{m=1}^{\eta_{\text{b}}} \sum_{j=1}^{\eta_{\text{p}}} \Big( \widehat{y}^{(m)}(k_j) - y^{(m)}(k_j) \Big)^2\\
+& \frac{1}{\eta_{\text{ROI}}} \sum_{m=1}^{\eta_{\text{b}}} \sum_{l=1}^{\eta_{\text{r}}} M_{\text{ROI}}(r_l) \Bigg[ \Big(\mathcal{R}\big[\widehat{\chi}^{(m)}(r_l)\big] - \mathcal{R}\big[\chi^{(m)}(r_l)\big]\Big)^2 
+ \Big(\mathcal{I}\big[\widehat{\chi}^{(m)}(r_l)\big] - \mathcal{I}\big[\chi^{(m)}(r_l)\big]\Big)^2 \Bigg]. 
\end{aligned}
\end{equation}
\end{widetext}

Here, $\eta_{\text{b}}$ represents the number of samples in a train batch. The index $j$ iterates over the $\eta_{\text{p}}$ discrete data points along the photoelectron wave number axis ($k_j$), while the index $l$ iterates over the $\eta_{\text{r}}$ discrete points defining the transformed radial distance grid ($r_l$). During training, the discrete coordinates $k_j$ are passed directly into the trunk network to generate the point-wise predictions $\widehat{y}^{(m)}(k_j)$. The normalization factor $\eta_{\text{ROI}}$ denotes the total number of discrete points along the $r_l$ grid that fall within the region of interest (ROI) defined by the mask $M_{\text{ROI}}$. 

Concurrently, the $R$-space terms specifically evaluate the accuracy of the predicted $R$-space spectrum between 1.0 and 4.0 \AA. The $k$-space signals are first multiplied by a Kaiser-Bessel window $W(k)$ and transformed into $R$-space via an FFT ($\mathcal{F}$) using standard Larch normalization~\cite{Newville_2013}. The transformed predicted and ground truth complex signals are defined as:
\begin{equation}\label{eq:fft}
    \begin{array}{ll}
       \widehat{\chi}^{(m)}(r)  =&\frac{\mathrm{i}  \Delta k}{\sqrt{\pi}} \Big( \mathcal{F} \big\{ W(k) \widehat{y}^{(m)}(k) \big\} \Big)^*, \\
        \chi^{(m)}(r) = & \frac{\mathrm{i} \Delta k}{\sqrt{\pi}} \Big( \mathcal{F} \big\{ W(k) y^{(m)}(k) \big\} \Big)^*,
    \end{array}
\end{equation}
where $\widehat{\chi}(r)$ is the predicted signal, $\mathrm{i}$ is the imaginary unit, and the asterisk ($^*$) denotes the complex conjugate, applied to align the mathematical transform with the physical phase conventions of the outgoing photoelectron wave \cite{Newville_2013}.

The $k$-space term (the first term of the loss function) drives the predicted $k$-space EXAFS to match the ground truth data at each discrete point along the wave number grid. The 1.0 \AA\ to 4.0 \AA\ target region is isolated by applying a predefined mask to the resulting $R$-space signal. By minimizing the error in both the real ($\mathcal{R}$) and imaginary ($\mathcal{I}$) components of this masked signal alongside the raw $k$-space data, the model is constrained to accurately reproduce the broad oscillatory features while explicitly prioritizing the physical structure of the first coordination shell. 

The structural parameters of the network are detailed in Appendix~\ref{sec:appendixNetwork} and are available in the accompanying code repository.

\section{Results}\label{sec:results}
To systematically assess the network's ability to predict the longest horizon on the shortest input, we evaluated five distinct models (denoted M1 -- M5) trained on input domains, each starting at 0.5~\AA$^{-1}$ and extending to 5.12~\AA$^{-1}$, 7.25~\AA$^{-1}$, 8.87~\AA$^{-1}$, 10.25~\AA$^{-1} $, and 12~\AA$^{-1}$, respectively. Using the curated dataset and preprocessing pipeline detailed in Section~\ref{sec:data_pipeline}, the models were optimized using the loss function outlined in Equation~\ref{eq:loss_func}. The following subsections analyze the network's predictive capabilities across varying $k$-space domains, its ability to reconstruct physical coordination shells, and its generalization to unseen configurations.

\subsection{Prediction of the EXAFS spectrum}
Extrapolating predictions to higher $k$-values is particularly difficult due to the natural decay of the EXAFS signal. At extended $k$-ranges, the signal-to-noise ratio drops significantly, meaning the network must maintain exceptional precision to accurately predict the subtle, high-frequency scattering oscillations without amplifying noise.

\begin{figure}
    \centering
    \includegraphics[width=\linewidth]{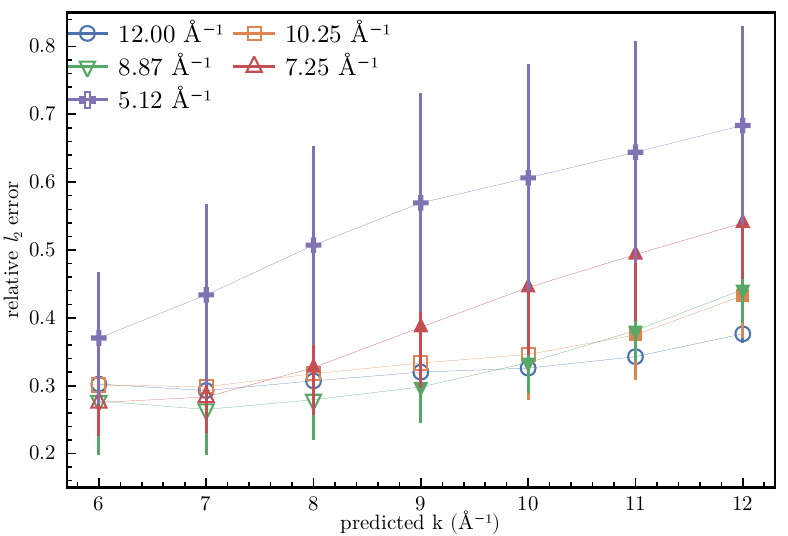}
    \caption{Relative $\ell_2$ norm error for different EXAFS prediction horizons of networks trained on $k^3\chi(k)$ spectra of varying length. Data points represent the mean error across 10 independent train seeds, with error bars indicating one standard deviation. Hollow markers indicate predictions that overlap with the input data, while solid markers are used for predictions that are outside of the range of the input data.}
    \label{fig:fftPredictions}
\end{figure}

We evaluated the ability of our network to predict the $k^3 \chi_{\text{in}}^{(m)}$ spectrum beyond the domain of the input data. To ensure the robustness of our results and account for variance in model initialization, we trained and evaluated each of the five models across 10 independent seeds. While the input ranges varied across the five models as previously described, the target EXAFS $k$-space domain remained constant at $0.5$ \AA$^{-1}$ $< k < 12$ \AA$^{-1}$ during training.  Figure~\ref{fig:fftPredictions} shows the relative $\ell_2$ error for the five models evaluated on the test set (individual box plots showing the complete distribution for each model are provided in Appendix~\ref{app:boxplots_seeds}). The relative $\ell_2$ error is defined as:
\begin{equation}
    \text{relative $\ell_2$ error} = \frac{\Vert \widehat{y}(k) - y(k)\Vert_2}{\Vert y(k)\Vert_2}
\end{equation}
where $\Vert \cdot \Vert_2$ denotes the $\ell_2$ norm, and $\widehat{y}(k)$ and $y(k)$ represent the DeepONet predictions and the experimental spectra, respectively.

We computed these relative errors based on predictions across varying lengths of the $k$-space spectrum. As illustrated in Figure~\ref{fig:fftPredictions}, the relative $\ell_2$ error generally increases for all models as the target prediction window is extended to higher $k$-values from 6~\AA$^{-1}$ up to 12~\AA$^{-1}$. However, the models scale differently, and these trends remain consistent across the seed distribution. M1 has the highest relative $\ell_2$ error across all $k$ values, as it corresponds to the most severely truncated input. M2 performs well at lower ranges, with its mean error outperforming M5 at $k=6$~\AA$^{-1}$ through $7$~\AA$^{-1}$, but the error increases beyond $k=8$~\AA$^{-1}$, resulting in the second largest relative error by $k=12$~\AA$^{-1}$. Interestingly, the M3 model mean error outperforms M4 and M5 at $k=6$~\AA$^{-1}$ through $k=9$~\AA$^{-1}$, before rising in error just above the M5 model and staying comparable to the M4 model through k=12~\AA$^{-1}$. M5, M4, and M3 maintain the most robust predictions. Their error distributions track closely on the entire domain, while ultimately achieving the lowest overall mean error and the tightest variance at higher $k$ values. Remarkably, the M3 and M4 models show that even with reduced input data, we still achieved strong predictive accuracy across higher $k$-values while preserving low variance.

\begin{figure*}
    \centering
    \includegraphics[width=1\linewidth]{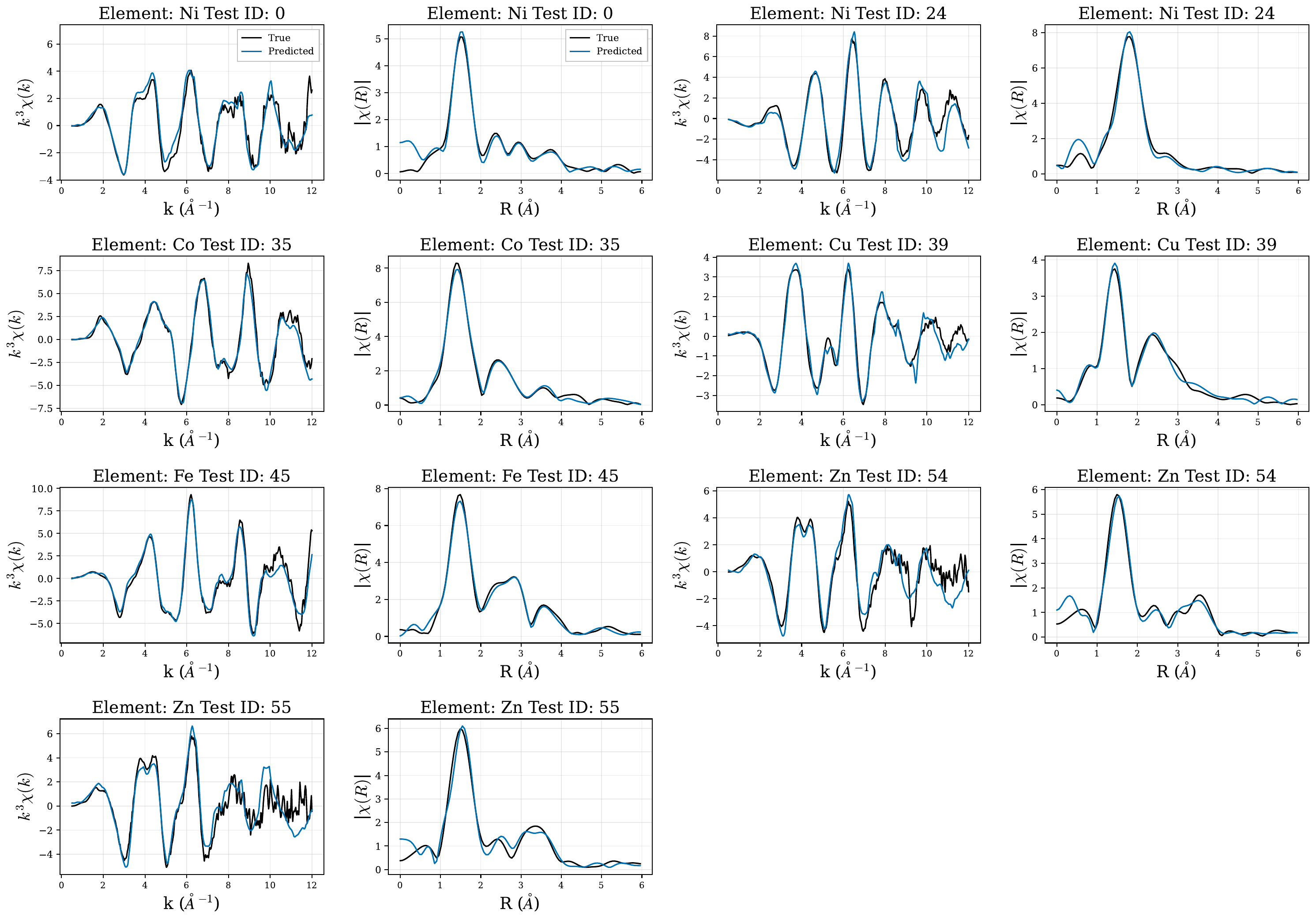}
    \caption{Comparison of seven experimental and predicted EXAFS spectra utilizing the M3 model. The samples are arranged in a grid where each is represented by an adjacent pair of plots: the $k$-space data is shown first, immediately followed by its corresponding $R$-space magnitudes. Representative samples are shown for Ni, Co, Cu, Fe and Zn. The windowing and FFT were conducted as discussed in Equation~\ref{eq:fft} using parameters listed in Appendix~\ref{sec:appendixNetwork}.}
    \label{fig:combo_results}
\end{figure*}

In the following evaluation of the networks' performance, we will focus on the M3 model. Because performance across the 10 train seeds is highly consistent, we selected the one with the relative $\ell_2$ error closest to the mean from this ensemble. Figure~\ref{fig:combo_results} highlights a subset of these results, directly comparing the experimental data against the network's predictions in both $k$-space and $R$-space. These seven examples, spanning Co, Cu, Fe, Ni, and Zn were selected from the broader test set of 58 test samples. These samples were also fit using \exafspak and are further discussed in Section~\ref{subsec:feff_fitting}. They effectively demonstrated the model's capacity to reconstruct both the high-frequency scattering oscillations and the corresponding physical coordination shell structures across a variety of transition metals.
Appendix~\ref{app:loss_plots} contains the loss plots for each model, representing the specific run from each ensemble with an $\ell_2$ error closest to the mean.

\subsection{Validation: FEFF Analysis}\label{sec:feff}
While the network is trained to minimize the point-by-point difference between the predicted spectrum and the ground truth, researchers are interested in the interpretation of the spectrum by solving the EXAFS equation:
\begin{align*}    
\chi (k)= & \\
& \sum_{j}\frac{N_{j}S_{0}^{2}}{kR_{j}^{2}}F_{j}(k)e^{-2R_{j}/\lambda (k)}e^{-2k^{2}\sigma _{j}^{2}}\\
& \qquad \times \sin [2kR_{j}+\delta _{j}(k)],
\end{align*}
where $k$ is the photoelectron wavenumber, $j$ is the index of the neighboring atom shell, $N$ is the coordination number (number of neighboring atoms in the $j$-th shell), $S_{0}^{2}$ is the amplitude reduction factor due to many-body effects and relaxation of the absorbing atom, $R_{j}$ is the half-path length or distance between the absorbing atom and the neighboring atoms in shell $j$, $F_j(k)$ is the back-scattering amplitude of the neighboring atom, $\lambda(k)$ is the mean free path of the photoelectron, which limits how far the wave can travel and coherently scatter back, $\sigma_{j}^{2}$ is the Debye-Waller factor, representing the mean-square relative displacement (static and thermal disorder) between the absorber and the neighbors, and $\delta_j(k)$ is the total phase shift experienced by the photoelectron wave as it scatters.
To assess the accuracy of structural parameters derived from DeepONet-predicted EXAFS spectra, we compared them with parameters obtained from fits to the corresponding experimental EXAFS data. For seven samples, FEFF-generated~\cite{Rehr2010ParameterfreeCO, kas2021advancedcalculationsxrayspectroscopies, rehr2000theoretical} spectra were fit to both the predicted and experimental datasets. In Section~\ref{subsec:feff_fitting}, a subject matter expert carried out this comparison, while in Section~\ref{sec:toyfeff_testSample}, we used an automated comparison across the whole test set. In other words, we answer the question: How much does the network prediction contribute to the ``correct'' spectrum interpretation? 

\subsubsection{Manual FEFF Fitting}\label{subsec:feff_fitting}

Seven test samples with known structures~\cite{Kau1987, Qiu2010, Can2023, Sarangi2009, Zhao2026}, covering the Fe, Co, Ni, Cu and Zn K edges, were analyzed with \exafspak. Each experimental spectrum was fitted in full to give the reference fit, which has four shells in every sample; a Hamilton \cite{Hamilton1965} test with a 0.95 confidence interval was used to determine whether a shell involving $N \geq 2$  should be separated into two closely spaced shells. We compare the first and second shells of each sample, defined as the two shortest-distance shells of the reference fit. They are separated by 0.19--0.89~\AA, above the 0.158~\AA\ resolution that \exafspak reports for a $k$-range of $2.03$ through $12.00$~\AA$^{-1}$.

\begin{figure*}
    \centering
    \includegraphics[width=\linewidth]{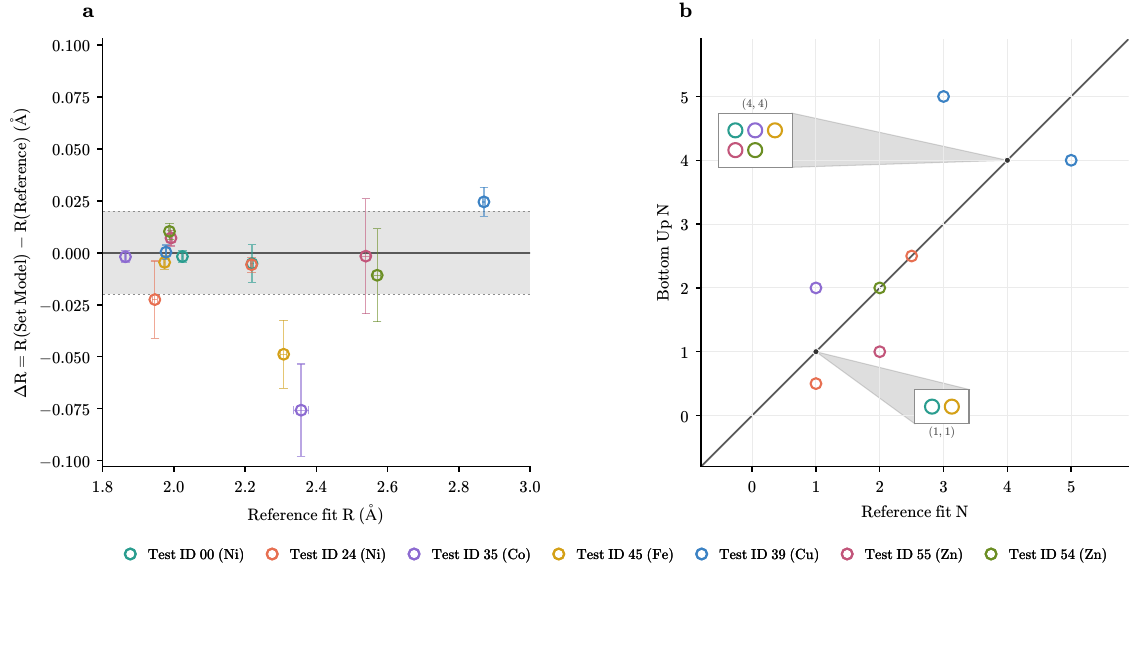}
    \caption{Fits to M3 data compared with the reference fit for the first and second shells of each sample. (a) Difference $\Delta R = R$(set model) - $R$(reference) against $R$ of the reference fit; dotted lines, $\pm 0.02$~\AA. Vertical error bars are the two standard errors combined in quadrature in (a). (b) Coordination number $N$ of the bottom-up fit plotted against N of the reference fit. Each bottom-up shell was matched to the nearest unused reference shell within 0.30 \AA, irrespective of atom type. Shells with identical coordinates are packed into a grid centered on that coordinate and enclosed by a gray box; solid line, equal $N$. Color denotes the sample (K edge; Test ID 0, Ni; Test ID 24, Ni; Test ID 35, Co; Test ID 45, Fe; Test ID 39, Cu; Test ID 55 Zn; Test ID 54 Zn)}
    \label{fig:exafspak_fits}
\end{figure*}

Spectra predicted from M3 were fitted in two ways (Figures~\labelcref{fig:exafspak_fits,fig:exafspak_fits_all}). The first, denoted as set model fit, the shell identifiers and $N$ were held at the reference values, so that differences in distance are not influenced by correlation with $N$. The set model fit is used to evaluate the DeepONet's accuracy of $R$ to the reference fit. When comparing the set model and reference fits, 6 of 7 of the first shells and 4 of 7 of the second shells are within 0.02~\AA, which is the expected precision of EXAFS for bond lengths~\cite{PennerHahn2003}. While 3 second-shell neighbors fall outside this range, second-shell distances are less precise because of lower amplitude and larger disorder contributions, so a deviation from the expected value beyond 0.02~\AA\ is not unanticipated and does not indicate a significant disagreement.  

The second fit is a bottom-up approach, in which shells were added one at a time (selected by the best fit quality, i.e., F-factor), until four were present. The bottom-up approach will test whether an experimenter is able to come to a conclusion similar to the reference in relation to $N$ and the identity of the neighboring atom. All 14 reference shells were matched to a bottom-up shell within 0.30~\AA\ in Figure~\ref{fig:exafspak_fits}b.  The coordination numbers were identical for 9 of 14 shells and within $\pm 1$ for 13 of 14, well within error for EXAFS~\cite{EggersBorkenstein1989}. The only instance of $\Delta N$ being 2 is the Test ID 39 second shell (3 against 5). Furthermore, with biologic context, the neighboring atom identities were reproduced in all 14 shells. When manually fit, the DeepONet-predicted spectra can reproduce experimental results with a high degree of confidence, with accuracy in the interatomic distance as well as delivering accurate coordination numbers and chemical identities from an experimenter with biologic context. Results for all 28 shells are in Appendix~\ref{App:EXAFS_fit}.

\subsubsection{Automated FEFF Fitting}
\label{sec:toyfeff_testSample}

\begin{figure*}
    \centering
    \includegraphics[width=\linewidth]{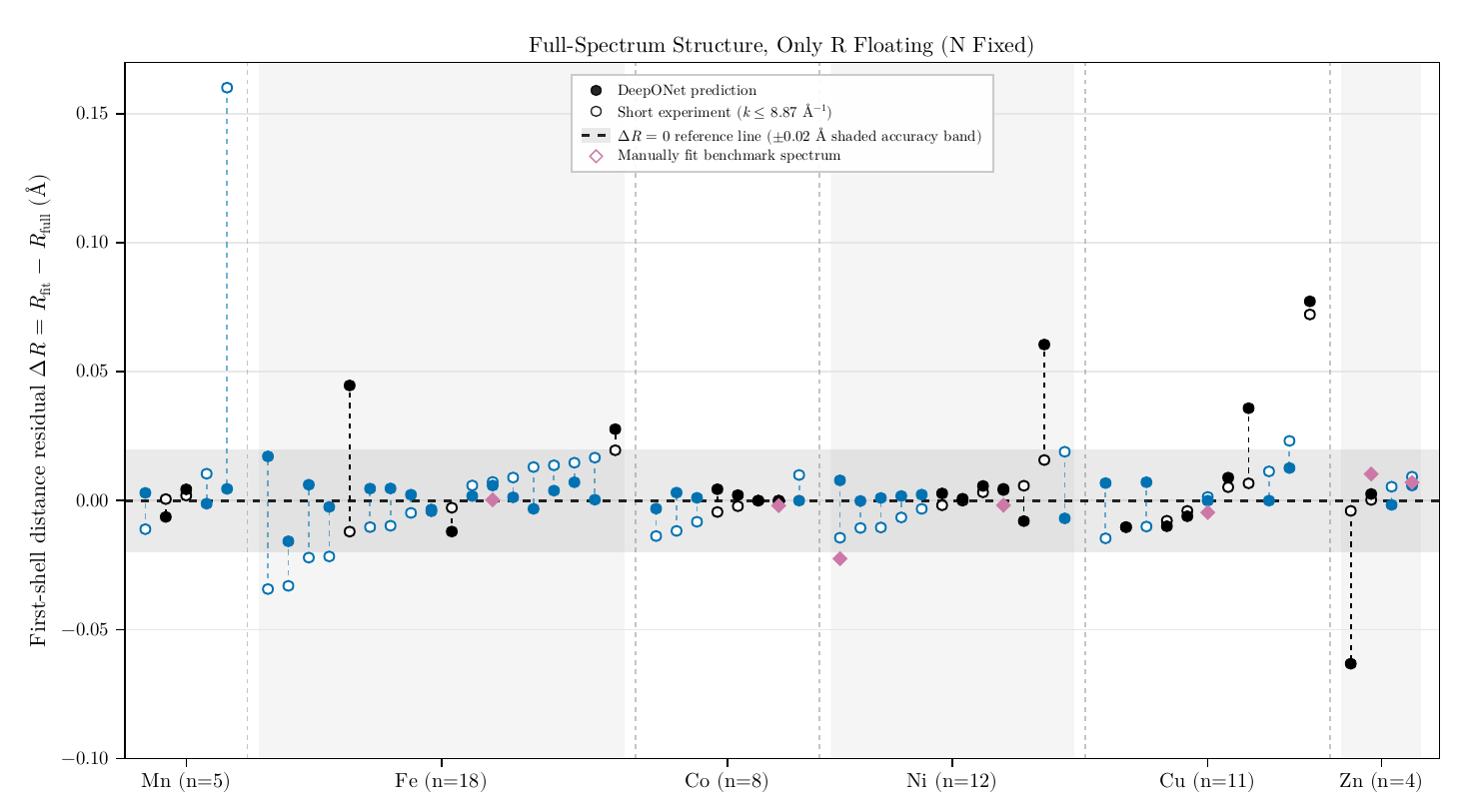}
    \caption{Sample-by-sample breakdown of how closely the network prediction and the short EXAFS spectrum reproduce the fitting of the first-shell distance relative to the fit to the full spectrum. Colored markers indicate improvement of the DeepONet prediction compared to the short spectrum. First-shell fits from the network output have a mean average error of $9.5$~m\AA, compared to $31$~m\AA\ for the short spectrum.}
    \label{fig:element_matched_R_comparision}
\end{figure*}

To validate the structural interpretation across the whole test sample, we developed a FEFF-based fitter that applies ligand templates to the sample and mimics the workflow of a subject matter expert. Without ground truth information for the samples considered in this study, our baseline is the structure obtained from the full experimental spectrum in a blind fit. A statistical penalty is imposed on structures with a large number of paths to prevent overfitting. Additionally, the number of shells to be fit cannot exceed four. Using this method, the number of shells found was $1.6 \pm 0.6$. The winning structure is then fit to the predicted and the short experimental spectrum while keeping the shell distances as free parameters. $\Delta E_{0}$ and the Debye-Waller factor $\sigma^2$ are always free parameters. The results show that for most of the test samples, the DeepONet prediction improves the fit of the first shell over the corresponding short experimental spectrum; see Figure~\ref{fig:element_matched_R_comparision}. 

\subsection{Ablation Studies: Extrapolation}\label{sec:extrapolation}

To evaluate the models' ability to extrapolate to samples with different absorber metal atoms, we trained independent network configurations by systematically omitting Mn, Cu, and Zn from the train set and evaluating performance on the held-out element. These experiments were categorized by the structural similarity of the ablated element to the remaining elements in the train set. 

We selected Mn to test extrapolation to an unseen element with an atomic mass, ionic radii, and electron configurations similar to Fe's. Similarly, Cu assesses generalization to a distinct coordination environment that still retains structural overlaps with the remaining transition metals. We also selected Zn because its redox-inert characteristics and local structure deviate the most from those of the other elements; it serves as a rigorous baseline for testing extrapolation to completely novel configurations. 

\begin{figure*}
    \centering
    \includegraphics[width=\linewidth]{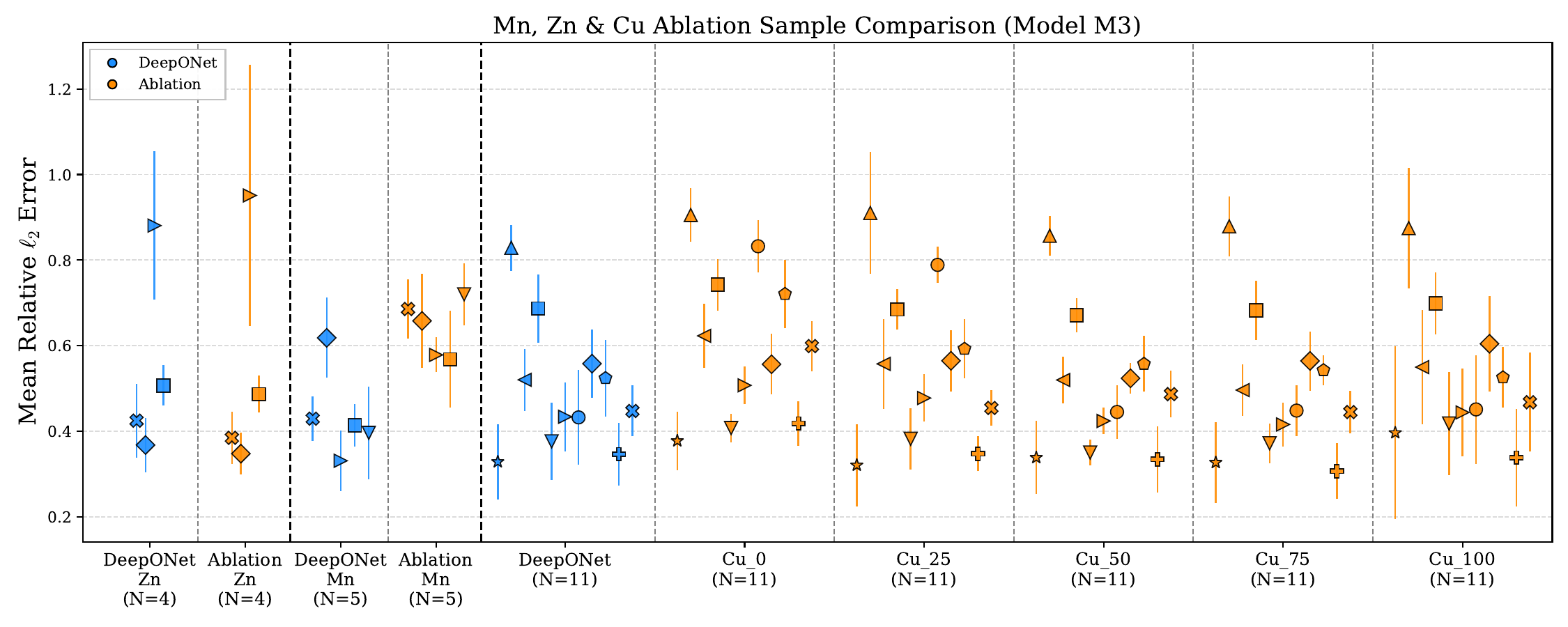}
    \caption{Sample-level mean relative $\ell_2$ error across ten model seed initializations comparison for individual test samples, comparing the DeepONet model M3 and element-ablation models across held-out elements (Zn, Mn and Cu). Each distinct marker shape identifies a unique test sample. Error bars represent $\pm 1$ standard deviation across the ten seeds. Vertical dark dashed lines separate element domains, and lighter dashed lines show individual ablation levels.}
  
    \label{fig:scatter_infer}
\end{figure*}

Figure \ref{fig:scatter_infer} illustrates the mean relative $\ell_2$ error comparison for individual test held-out elements across the ten model seed initializations using model M3 configuration, tested on 5 Mn, 11 Cu, and 4 Zn samples. In the ablation study, most of the samples exhibited comparable relative $\ell_2$ errors, indicating that the networks successfully learned underlying structural features from the remaining train elements and transferred them to Zn, Mn, and Cu. The DeepONet models generally demonstrated lower overall errors for the Cu and Mn studies, benefiting from explicit training on 45 Mn and 102 Cu spectra in the full train set. Interestingly, the DeepONet model for Zn showed 3 of the 4 test samples yielding slightly higher errors than its ablation counterpart, despite the ablation model having no structural foundation to extrapolate from. This behavior likely stems from fundamental coordination differences between Zn and the other transition metals (e.g., Fe, Ni) used in training. While Cu and Mn share structural and geometric similarities with the train set, Zn possesses a filled d-orbital shell and cannot undergo oxidation or reduction. It is important to note that of all the samples, Zn had a significantly smaller train set (21), which may account for the similarly wide error for both the main model and the ablation study.   

To further evaluate the framework's sensitivity to element-specific data availability, we conducted a dataset scaling study using Cu as a representative case. We evaluated six distinct network configurations on the same held-out test set ($N = 11$): the DeepONet model and five Cu-ablated configurations ranging from a zero-data baseline (Cu\_0) to datasets containing 25, 50, 75, and 100 randomly selected Cu samples (Cu\_25 through Cu\_100). Remarkably, the zero-data baseline Cu\_0 demonstrated strong generalization performance, achieving relative $\ell_2$ errors comparable to models trained with Cu data. Increasing the Cu train set size beyond Cu\_25 did not reduce all sample error, which may indicate that the network learned its structural geometry. However, variations across individual seed initializations remain non-trivial, highlighting the influence of random weight initialization when navigating complex, high-dimensional loss landscapes in operator learning.

\subsection{DeepONet Training on Absorption Spectra \texorpdfstring{$\mu(E)$}{mu(E)}}\label{sec:mue_results}
In this section, we test the ability of our modified DeepONet to predict EXAFS signals directly from absorption spectra $\mu(E)$ in scenarios where background splines are unavailable. To maintain direct comparability with our $k$-space experiments, we evaluated five model configurations trained on energy windows equivalent in cutoff range to our $k$-space truncations (spanning from $-50\text{~eV}$ up to $100\text{~eV}$, $200\text{~eV}$, $300\text{~eV}$, $400\text{~eV}$, and $548.6\text{~eV}$). Using the dataset described in Section~\ref{sec:data_pipeline}, models were optimized via the loss function in Equation~\ref{eq:loss_func}. Full architecture details for the $\mu(E)$ model variant are provided in Figure~\ref{fig:mue2exafsArchitecture} in Appendix~\ref{app:mue_arch} and the network parameters in Table \ref{tab:network_arch} in Appendix~\ref{sec:appendixNetwork}.

As shown in Figure~\ref{fig:mue_l2_comparison} located in Appendix~\ref{app:mue_arch}, the relative $\ell_2$ error across varying target $k$-space windows closely mirrors the trends observed in the $k$-space models. Models trained on wider $\mu(E)$ domains (e.g., 300~eV, $400\text{~eV}$ and $548.6\text{~eV}$) achieve performance comparable to their M3, M4 and M5 $k$-space counterparts. These results demonstrate that DeepONet can implicitly learn the background transformation directly from $\mu(E)$ without requiring preprocessed spline subtraction, making it viable for automated or raw-data processing pipelines.

\section{Summary and Conclusions}
\label{sec:summaryConclusions}

Producing and analyzing EXAFS spectra is traditionally a time-intensive process due to the rapidly decreasing signal-to-noise ratio at higher energies. To address this bottleneck, we developed a modified DeepONet architecture designed to predict full EXAFS features directly from truncated EXAFS input scans. Using a diverse, curated dataset of 564 experimental biological spectra collected at the SSRL, our approach represents an advancement over previous ML models that relied primarily on simulated data.

To optimize the network's physical accuracy, we implemented a custom loss function that simultaneously evaluates predictions in both $k$-space and $R$-space, using a custom fast Fourier transform matched to the standard Larch normalization. We evaluated model performance across five truncated $k^3 \chi(k)$ spectra, each starting at 0.5~\AA$^{-1}$ and extending to M1, M2, M3, M4 and M5 as well as equivalent energy-domain $\mu(E)$ absorption spectra (extending to 100~eV, 200~eV, 300~eV, 400~eV, and 548.6~eV). Our results demonstrate that the network successfully predicts relevant EXAFS features under both regimes. Specifically, models trained on turncated $k^3 \chi(k)$ inputs extending to 8.87~\AA$^{-1}$ and 12~\AA$^{-1}$ produced the lowest relative $\ell_2$ errors when predicting the EXAFS spectrum to $k=12$ \AA$^{-1}$. We also found that truncating to a 5.12~\AA$^{-1}$ range significantly degraded the predictive accuracy by failing to capture the necessary frequency information. Ultimately, models M3, M4 and M5 emerged as the top-performing configurations.

Spectral predictions of M3 recovered the same first-shell structural conclusions utilizing manual EXAFS fitting, including coordination number within error and first-shell atom distances within 0.02~\AA . Second-shell distances showed larger deviations, consistent with lower amplitude, greater disorder, and stronger parameter correlations. These results indicate that predicted spectra can capture the essential coordination environment and  could be used to pre-screen candidate structures, prioritize samples, and reduce sample collection time. The automated FEFF fits verified this finding on the entire test set.

Scans truncated at 8.87~\AA$^{-1}$ (M3) require $\sim$7.5~min less of a typical 30~min acquisition, a 25\% reduction, and scans truncated at 10.25~\AA$^{-1}$  (M4) require $\sim$4.9 min less, a 16\% reduction. These estimates assume a $k^2$-weighted EXAFS dwell of 1–10~s and $\sim$18~min of XANES and edge acquisition per scan. Savings scale with the number of averaged scans.
Photoreducible and radiation-sensitive metalloproteins, such as Cu(II) and high-valent Mn sites, undergo X-ray-induced changes often in a single scan, which limits the high-$k$ signal-to-noise available for EXAFS. Dilute proteins at metal concentrations well below 1~mM require scan times that exceed available beamtime. Models that predict high-k EXAFS from short scans lower the exposure per spectrum by the fraction of scan time removed, 25\% for M3. A combination of fast measurements using continuous-scanning methods and DeepONet predictions can extend XAS to ultra-dilute and radiation-sensitive proteins outside the reach of current measurements.

Our ablation experiments map out the boundaries of the model's predictive domain, showing that generalizability is a function of structural representation. When encountering unique coordination shells with limited train data (e.g., Zn), the model struggles to extrapolate. These studies revealed that the learned features are more complex than just the identity of the absorber element. This was also demonstrated by adding Cu data beyond Cu\_25; not all sample errors were reduced. Future data-collection efforts should prioritize expanding the geometric diversity of the train set to ensure that a broad spectrum of coordination topologies is represented, rather than merely maximizing the number of distinct elements. As revealed by sample-tracking and multi-seed evaluations, random weight initialization introduces non-trivial baseline variance in how the network navigates these noisy loss landscapes. 

This work demonstrates that, while predicting full $k$-space EXAFS directly from truncated $k^3\chi(k)$ is highly complex, identifying the appropriate input range, i.e., M3, M4 and M5, provides the network with sufficient frequency information to accurately resolve high-frequency coordination shell structures.

\section{Software and Data Availability Statement}\label{sec:data_avail}

The code and data supporting the findings of this manuscript are publicly available in the repository at \url{https://github.com/pnnl/Deep_EXAFS}.

\begin{acknowledgments}
This work is supported by the U.S. Department of Energy, Office of Basic Energy Sciences program (Project No. 81805). The computational work was partially performed using PNNL Institutional Computing at Pacific Northwest National Laboratory. Pacific Northwest National Laboratory is a multi-program national laboratory operated for the U.S. Department of Energy by Battelle Memorial Institute under Contract No. DE-AC05-76RL01830. The use of the Stanford Synchrotron Radiation Lightsource, SLAC National Accelerator Laboratory, where data was collected, is supported by the U.S. Department of Energy, Office of Science, Office of Basic Energy Sciences Field Work Proposal 100593 and Biopreparedness Research Virtual Environment  Field Work Proposal 101018. 
JJK acknowledges support from the Theory Institute for Materials and Energy Spectroscopy at SLAC
(Grant No. FWP100291), which is funded by U.S. Department of Energy Office of Science BSE
DMSE Contract No. DE-AC02-76SF0051.
\end{acknowledgments}




\bibliography{apssamp} 

\clearpage
\appendix

\section{Network Architecture}
\label{sec:appendixNetwork}
The network was trained on an NVIDIA Tesla P100 GPU with 12 GB of memory. The network architecture, training loop, and evaluation metrics were implemented in \texttt{Python} using \texttt{JAX}, building on the modified DeepONet architecture~\cite{wang2022improved}. The structural parameters of the network are detailed in Table~\ref{tab:network_arch} and are available in the accompanying code repository.
\begin{table}[h]
    \caption{\label{tab:network_arch}%
   Network parameters used for training.}
    \centering
    \begin{ruledtabular}
    \begin{tabular}{lc}
        Parameter & Value / Setting \\
        \colrule
        \multicolumn{2}{c}{\textbf{Architecture \& Dimensions}} \\
        Branch Input Dimension & $\leq 400^*$ \\
        Trunk Input Dimension & 1 \\
        Encoder Dimension & 200 \\
        Branch Hidden Layers (Depth $\times$ Width) & $5 \times 200$ \\
        Trunk Hidden Layers (Depth $\times$ Width) & $5 \times 200$ \\
        Activation Function & SELU \\
        \colrule
        \multicolumn{2}{c}{\textbf{Optimization \& Training}} \\
        Optimizer & Adam \\
        Total Iterations & $150,000$ \\
        Initial Learning Rate & $5\times 10^{-5}$ \\
        Decay Rate  & 0.99 \\
        Decay Frequency & 2000 steps\\
        Wall Time & 37 min \\
        \colrule
        \multicolumn{2}{c}{\textbf{Data \& FFT Transformations}} \\
        Interpolation Points ($\eta_{\text{p}}$) & 400 \\
        FFT Grid Size  & $2^{11}$ ($2048$) \\
        $k$-space Fourier Window Range [$k_{\text{min}}, k_{\text{max}}$] & $[2.0, 10.5]\text{ \AA}^{-1}$ \\
        Fourier Window Taper ($dk$) & $3.0\text{ \AA}^{-1}$ \\
        FT Window Type & Kaiser-Bessel \\
        Mini-batch size ($\eta_b$) & 10 \\
        \colrule
        \multicolumn{2}{c}{\textbf{Loss Function \& Masking (Eq.~\ref{eq:loss_func})}} \\
        ROI Range [$r_{\text{min}}, r_{\text{max}}$] & $[1.0, 4.0]\text{ \AA}$ 
    \end{tabular}
    \end{ruledtabular}
    \footnotesize{*Max $\eta_{\text{p}}=400$ corresponds to full-range models ($k=12\text{ \AA}^{-1}$ / $548.6\text{ eV}$). Truncated models use fewer input dimension points.}
\end{table}

\section{Detailed Data Preparation Pipeline}\label{App:data_preparation}
As outlined in Section~\ref{sec:data_pipeline}, the input signals for our branch and trunk networks underwent a multi-step standardization process. We collected data samples from users of SSRL, representing experiments on Mn, Cu, Fe, Co, Zn and Ni metal centers collected over 10 years. Raw measurements were subjected to a systematic deglitching protocol to eliminate non-physical artifacts caused by crystal orientation changes or detector anomalies.  

Following the initial data cleaning steps, all signals were mapped onto uniform coordinate grids and normalized according to their domain representation. For our primary $k$-space EXAFS pipeline, the extracted $k^3\chi(k)$ profiles were interpolated onto a uniform fixed grid of $N_p = 400$ points and scaled via min-max normalization, bounding input features within $[0, 1]$.
For the evaluations using raw absorption spectra $\mu(E)$, the energy axis was transformed to relative energy $E-E_0$ using the nominal $E_0$ values provided directly in the raw data files to align the absorption edge at zero across all samples. These aligned profiles were truncated from $-50\text{~eV}$ to $548.6\text{~eV}$ ($k \approx 12\text{~\AA}^{-1}$) and interpolated onto a corresponding fixed 400-point energy grid. Each $\mu(E-E_0)$ spectrum was normalized by its mean intensity between 200~eV and 548.6~eV to scale high-energy oscillations near 1, followed by a shift of -1 to center baseline values approximately around zero.

Separately, for the target EXAFS signals, we interpolated the $k$ measurements onto a rigidly uniform, evenly spaced coordinate axis ranging from $k = 0.5\, \text{\AA}^{-1}$ to $k = 12\,\text{\AA}^{-1}$ with $N_{\text{p}} = 400$ grid points (399 intervals), yielding a uniform grid step size of $0.0288\,\text{\AA}^{-1}$ across all spectra before executing the transform. Although the trunk network does not inherently require a fixed grid, we interpolated all spectra to an identical, uniform grid. Maintaining this consistent spacing across the entire dataset is necessary to perform the FFTs used to evaluate the data in $R$-space. 

The interpolated $k$-space spectra were subsequently Fourier-transformed into $R$-space using an implementation following standard Larch normalization conventions, a well-established \texttt{Python} package for XAFS analysis \cite{Newville_2013}. Specifically, we implemented Kaiser-Bessel windowing and utilized a spectral range from $k_{\text{min}} = 2.0$ to $k_{\text{max}} = 10.5$ \AA$^{-1}$, with a window tapering width of $dk = 3.0$ \AA$^{-1}$ applied to define smooth transition regions at the boundaries of the window function. Because physical scattering paths are traditionally fit and interpreted in $R$-space to resolve molecular structures, it is important to preserve these localized geometric features. To maximize the fidelity and resolution of the resulting transformed profiles, the data arrays were zero-padded to $2^{11} = 2048$ measurements before applying the transform.

\section{Boxplots for Seed Initialization for each Model}\label{app:boxplots_seeds}

\begin{figure*}[h]
    \centering
    \includegraphics[width=\textwidth]{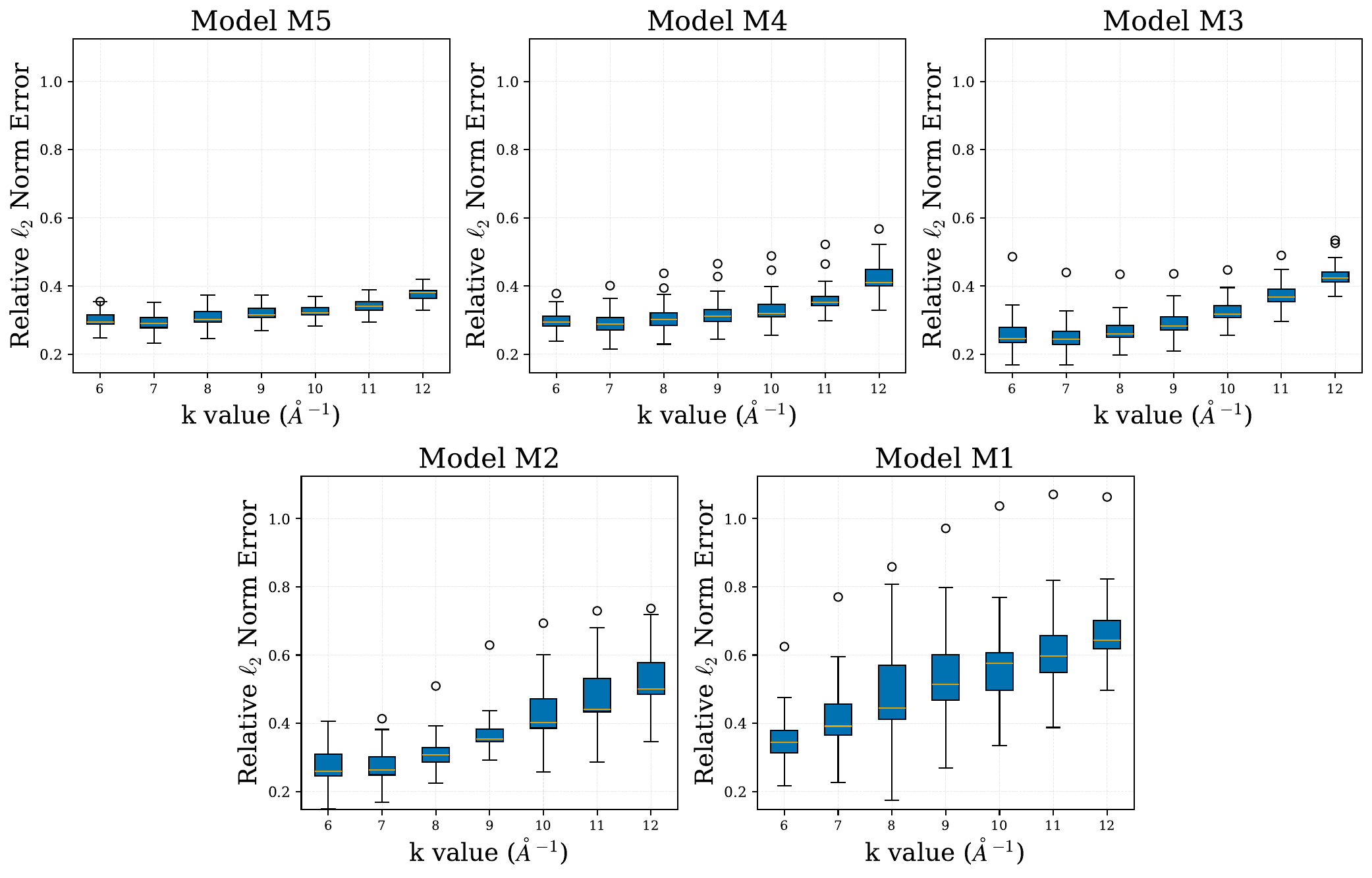}
    \caption{Distribution of the relative $\ell_2$ norm error across 10 independent train seeds for each of the five models as a function of the prediction horizon $k$ evaluated on the same test set of 58 samples across each seed. The horizontal orange lines denote the medians, the boxes span the interquartile range (IQR), the whiskers extend to $1.5 \times \text{IQR}$, and open circles indicate statistical outliers.}
    \label{fig:boxplots_seeds}
\end{figure*}

Figure \ref{fig:boxplots_seeds} provides the complete distribution of the relative $\ell_2$ norm error across 10 independent train seeds for each of the five k-space models. These boxplots illustrate the variance and performance of each model configuration as a function of the prediction horizon $k$.

\section{Loss Plots}\label{app:loss_plots}

\begin{figure*}[h]
    \centering
    \includegraphics[scale=.5]{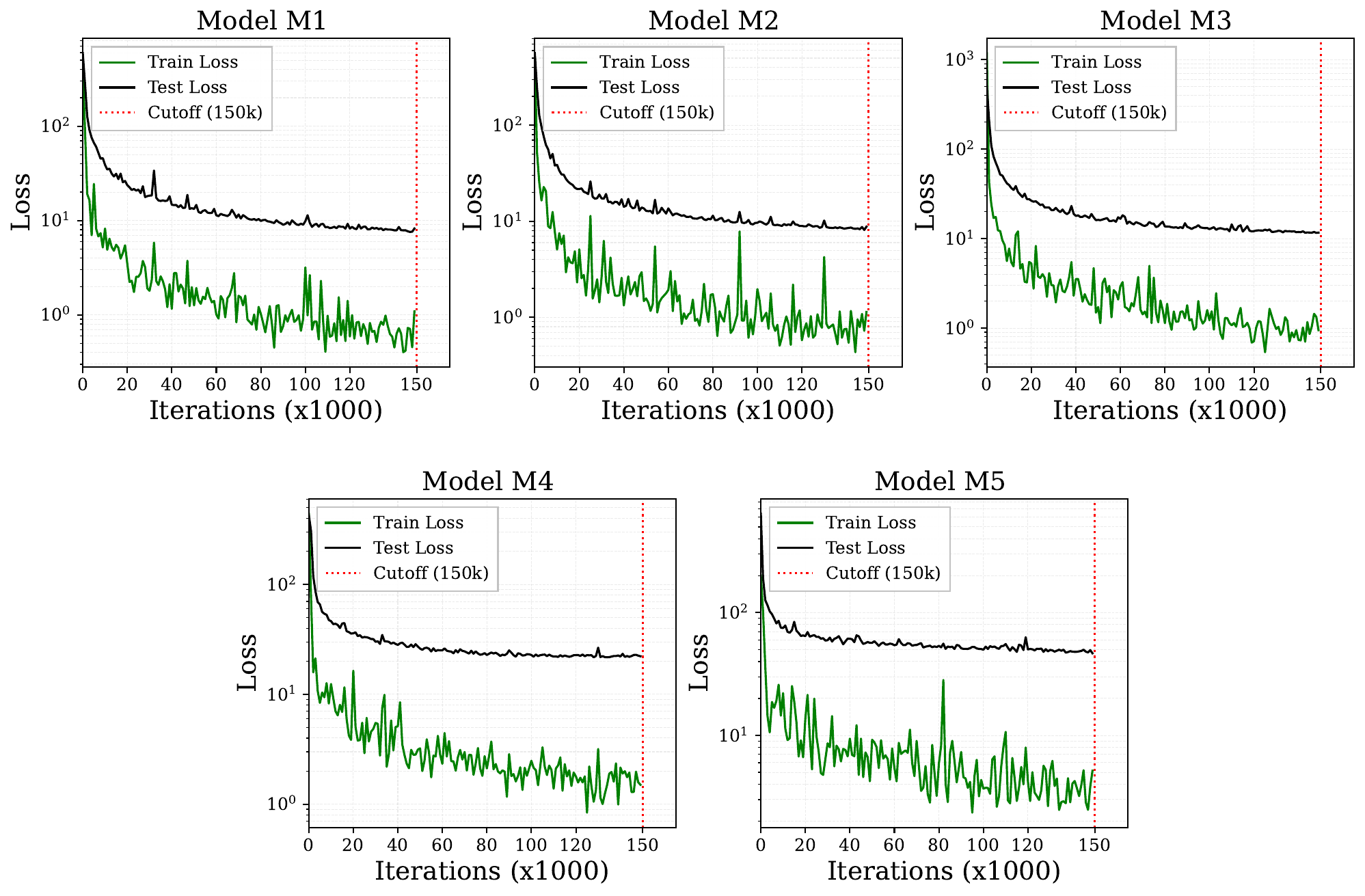}
    
    \caption{DeepONet train (green) and test (black) loss curves demonstrating test stabilization. For each model, the plotted curves correspond to the independent seed run whose relative $\ell_2$ error was closest to the ensemble mean.  Both training and test MSE values exhibit robust, steady minimization, confirming consistent generalization across all five models.}
    \label{fig:five_figures_loss}
\end{figure*}

Figure \ref{fig:five_figures_loss} contains the train and test loss curves that demonstrated test stabilization for each model. The plotted curves correspond to the specific run from each ensemble whose relative $\ell_2$ error was closest to the mean. 

\section{Network Architecture for Absorption Spectra Input \texorpdfstring{$\mu(E)$}{mu(E)}}\label{app:mue_arch}

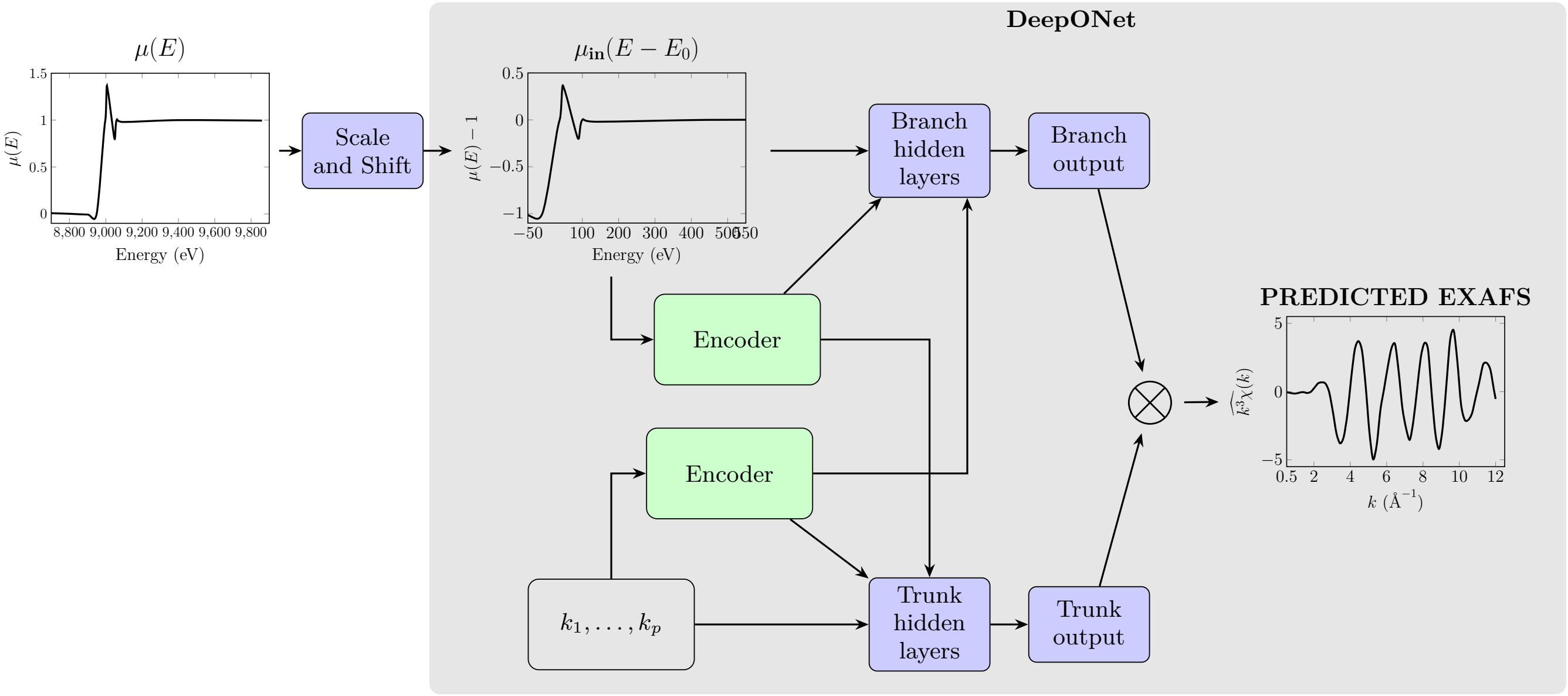
\begin{figure*}
    \centering
    \resizebox{\textwidth}{!}{
    \begin{tikzpicture}[
      node distance=1.3cm and 1.6cm,
      box/.style={draw, rounded corners=4pt, minimum width=2.2cm, minimum height=1.2cm, align=center},
      smallbox/.style={draw, rounded corners=3pt, minimum width=1.6cm, minimum height=1cm, align=center},
      arrow/.style={-{Stealth[length=5pt,width=4pt]}, line width=0.7pt},
      circ/.style={circle, draw, thick, minimum size=0.6cm}
      ]
    

    \node (rawplot) at (-10, -1.5) {
        \begin{tikzpicture}[scale=0.45]
          \begin{axis}[title={\textbf{$\mu(E)$}},title style={font=\huge},label style={font=\Large}, ticklabel style={font=\large}, 
            xlabel={Energy (eV)},
            ylabel={ $\mu(E)$},
            xmin=8700, xmax=9900,
            ymin=-0.1, ymax=1.5,
            width=8cm,
            height=6cm,
            thick,
            legend style={at={(0.98,0.02)},anchor=south east},
            ]
            
            \addplot[smooth, black, ultra thick] table[row sep = \\] {
                x  y \\
              8700 0.008 \\ 8800 0.002 \\ 8900 -0.0065 \\ 8950 0.0021 \\
              8990 0.87  \\ 9000 1.05  \\ 9005 1.35    \\ 9010 1.33   \\
              9020 1.2   \\ 9040 .9    \\ 9050 .8      \\ 9060 1.00   \\
              9100 0.980 \\ 9400 1.0   \\ 9860 0.995   \\
            };
          \end{axis}
        \end{tikzpicture}
    };

    \node (plot) at (-3.7, -1.5) {
        \begin{tikzpicture}[scale=0.45] 
            \begin{axis}[title={\textbf{$\mu_{\text{in}}(E-E_0)$}},title style={font=\Large},
                xlabel={Energy (eV)}, ylabel={$\mu(E)-1$},label style={font=\Large}, ticklabel style={font=\Large}, title style={font=\huge},
                xtick={-50,100, 200, 300, 400, 500, 550},
                xmin = -50, xmax = 550, ymin=-1.1, ymax=0.5,
                thick, width=8cm, height=6cm,
                ]
                \addplot[smooth, black, ultra thick] table[row sep=\\, x expr=\thisrow{x}-8960,y expr=\thisrow{y}-1] {
                x  y \\
              8700 0.008 \\
              8800 0.002  \\ 8900 -0.0065 \\ 8950 0.0021 \\
              8990 0.87   \\ 9000 1.05   \\ 9005 1.35   \\
              9010 1.33   \\ 9020 1.2    \\ 9040 .9     \\
              9050 .8     \\ 9060 1.00   \\ 9100 0.980  \\
              9400 1.0    \\ 9600 1.0    \\
            };
              \end{axis}
            \end{tikzpicture}
        };
        
    \node[smallbox, fill=blue!20, right=.3cm of rawplot] (scale) {Scale\\ and Shift};
    \node[box, below=4cm of plot] (kdom) {$k_1, \dots, k_p$}; 
    \node[smallbox, fill=blue!20, right=1.3cm of plot] (branch2) {Branch \\ hidden \\layers};
\node[smallbox, fill=blue!20] (trunk2) at (branch2 |- kdom) {Trunk \\ hidden \\layers};
    \node[smallbox, fill=blue!20, right=.5cm of branch2] (bout) {Branch \\ output};
    \node[smallbox, fill=blue!20, right=.5cm of trunk2] (tout) {Trunk \\ output};
    
    \node[yshift=-0.2cm] (mul2) at ($(bout.east)!0.5!(tout.east)$) {\Huge $\otimes$};
    
    \node (exafs2) at (6.5, -4.8) {
        \begin{tikzpicture}[scale=0.45]
          \begin{axis}[title={\textbf{PREDICTED EXAFS}}, title style={font=\Large},
            xlabel={$k$ ($\text{\AA}^{-1}$)}, ylabel={$\widehat{k^3\chi}(k)$}, label style={font=\Large}, ticklabel style={font=\Large}, title style={font=\huge},
            xtick={0.5, 2,4,6,8,10,12},
            xmin=0.5, xmax=12.5, ymin=-5.5, ymax=5.5,
            width=8cm, height=6cm, thick]
            \addplot[smooth, black, ultra thick] table[row sep=\\] {
              x  y \\
              0.500 -0.044 \\ 0.615 -0.073 \\ 0.730 -0.105 \\ 0.845 -0.132 \\
              1.018 -0.136 \\ 1.220 -0.068 \\ 1.422 -0.036 \\ 1.624 -0.100 \\
              1.825 -0.017 \\ 2.027 0.287   \\ 2.229 0.608  \\ 2.431 0.681  \\
              2.632 0.593  \\ 2.834 -0.015 \\ 3.036 -1.427 \\ 3.238 -3.055 \\
              3.439 -3.790 \\ 3.641 -3.302 \\ 3.843 -1.625 \\ 4.045 0.942  \\
              4.246 3.071  \\ 4.448 3.698  \\ 4.650 2.956  \\ 4.852 0.326  \\
              5.053 -2.971 \\ 5.255 -4.953 \\ 5.457 -3.883 \\ 5.659 -1.335 \\
              5.860 0.209  \\ 6.062 1.810  \\ 6.264 3.169  \\ 6.466 3.466  \\
              6.667 1.420  \\ 6.869 -1.213 \\ 7.071 -2.692 \\ 7.273 -3.531 \\
              7.474 -2.140 \\ 7.676 0.157  \\ 7.878 2.487  \\ 8.080 3.554  \\
              8.281 3.063  \\ 8.483 -0.205 \\ 8.685 -3.084 \\ 8.887 -4.195 \\
              9.088 -2.615 \\ 9.290 0.506  \\ 9.492 3.742  \\ 9.694 4.471  \\
              9.895 2.195  \\ 10.097 -0.940 \\ 10.299 -2.068 \\ 10.501 -2.066 \\
              10.703 -1.581 \\ 10.904 -0.416 \\ 11.106 0.734  \\ 11.308 1.972  \\
              11.510 2.099  \\ 11.711 1.606  \\ 11.913 0.081  \\ 12.000 -0.536 \\
            };
          \end{axis}
        \end{tikzpicture}
    };
    
    \node[box, fill=green!20] (encoder_u) at ($(plot.east)!0.2!(branch2.west)+(-0.7,-2.5)$) {Encoder};
    \node[box, fill=green!20] (encoder_y) at ($(kdom.east)!0.2!(trunk2.west)+(0,2.0)$) {Encoder};
    
    \draw[arrow] (encoder_u.east) -- ++(.5,0) -| (trunk2.north);
    \draw[arrow] (encoder_y.east) -- ++(.9,0) -| ([xshift=.5cm]branch2.south);
    
    \draw[arrow] (rawplot) -- (scale);
    \draw[arrow] (scale) -- (plot);
    \draw[arrow] (plot) |- (encoder_u);
    \draw[arrow] (kdom) |- (encoder_y);
    \draw[arrow] (encoder_u) -- (branch2);
    \draw[arrow] (encoder_y) -- (trunk2);
    \draw[arrow] (plot) -- (branch2);
    \draw[arrow] (kdom) -- (trunk2);
    \draw[arrow] (branch2) -- (bout);
    \draw[arrow] (trunk2) -- (tout);
    \draw[arrow]  (bout) -- (mul2);
    \draw[arrow] (tout) -- (mul2);
    \draw[arrow] (mul2) -- (exafs2);
    
    
    \begin{scope}[on background layer]
    
    \node[fill=gray!20, rounded corners, fit=(plot) (kdom) (branch2) (trunk2) (bout) (tout) (mul2) (exafs2) (encoder_u) (encoder_y), inner sep=0.3cm, label={[anchor=north west] {\textbf{DeepONet}}}] {};
    \end{scope}
    
    \end{tikzpicture}
    }
    \caption{Schematic of a modified DeepONet framework. Preprocessed, scaled, and shifted $\mu(E)$ spectra are input to the branch network, while the continuous evaluation grid ($k_1, \dots, k_p$) is input to the trunk network. Both pathways utilize encoder modules integrated with their respective hidden layers to enhance feature extraction. The final EXAFS prediction is generated by combining the branch and trunk outputs via an inner product.}
    \label{fig:mue2exafsArchitecture}
\end{figure*}

\begin{figure}
    \centering
    \includegraphics[width=1\linewidth]{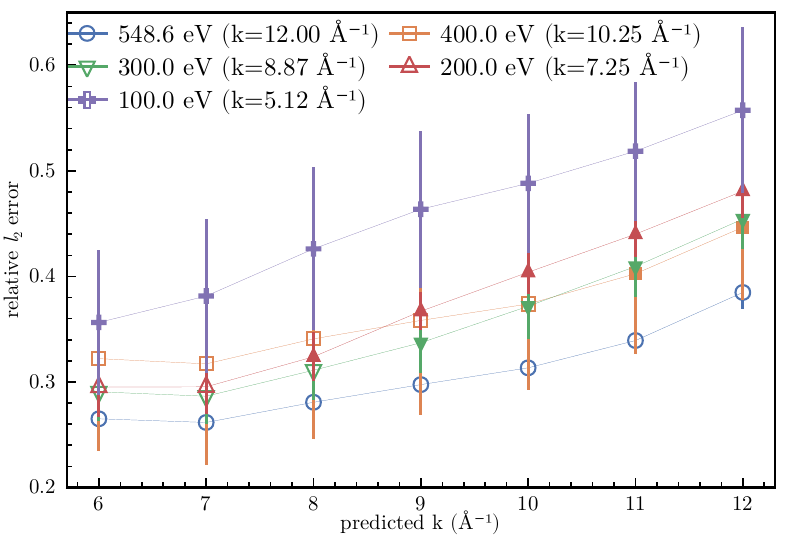}
    \caption{Relative $\ell_2$ norm error for different EXAFS prediction horizons evaluated on models trained directly on raw absorption spectra $\mu(E)$ across varying energy input ranges. Data points represent the mean error across 10 independent train seeds, with error bars indicating one standard deviation. Hollow markers indicate predictions that overlap with the input data, while solid markers are used for predictions that are outside of the range of  the input data.}
    \label{fig:mue_l2_comparison}
\end{figure}

Figure~\ref{fig:mue2exafsArchitecture} details the modified DeepONet architecture variant used to predict EXAFS signals directly from absorption spectra $\mu(E)$ inputs. It illustrates how the preprocessed, scaled, and shifted $\mu(E)$ spectra are integrated into the dual-network framework. Figure \ref{fig:mue_l2_comparison} provides the relative $\ell_2$ norm error for EXAFS prediction horizons evaluated on models trained directly on raw absorption spectra $\mu(E)$ across varying energy input ranges. 

\section{\exafspak Fitting }\label{App:EXAFS_fit}
\begin{figure*}
    \centering
    \includegraphics[width=1\linewidth]{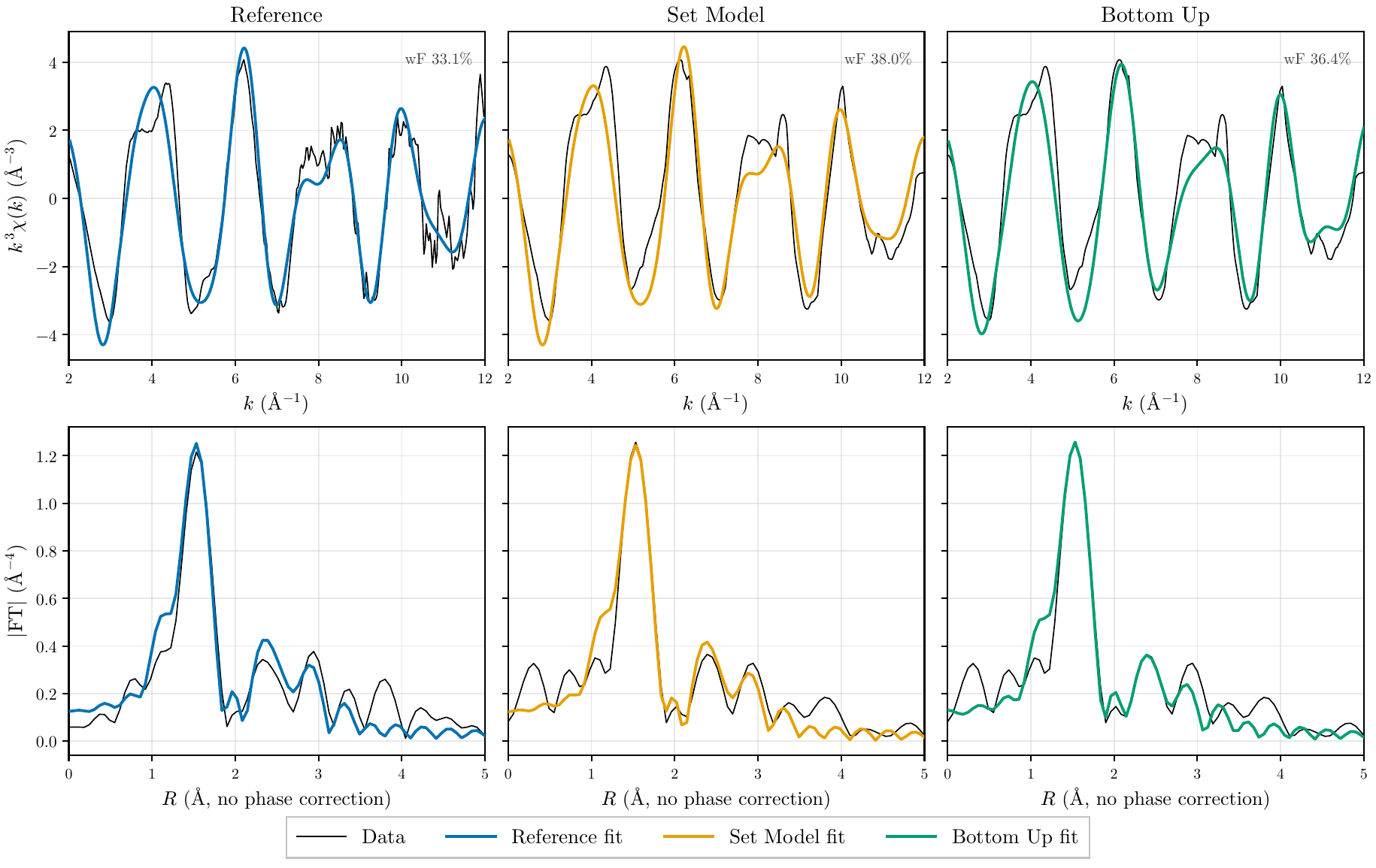}
    \caption{EXAFS data and fits for Test ID 0: Ni K-edge $k^3$-weighted EXAFS (top) and the Fourier-transform magnitude (bottom, no phase correction) for the Reference, Set Model and Bottom Up fits. Black lines are the data (M3 for Set Model and Bottom Up), and colored lines are the fits. wF is the weighted F-factor of each fit. }
    \label{fig:exafs_MCR}
\end{figure*}

\begin{figure*}
    \centering
    \includegraphics[width=1\linewidth]{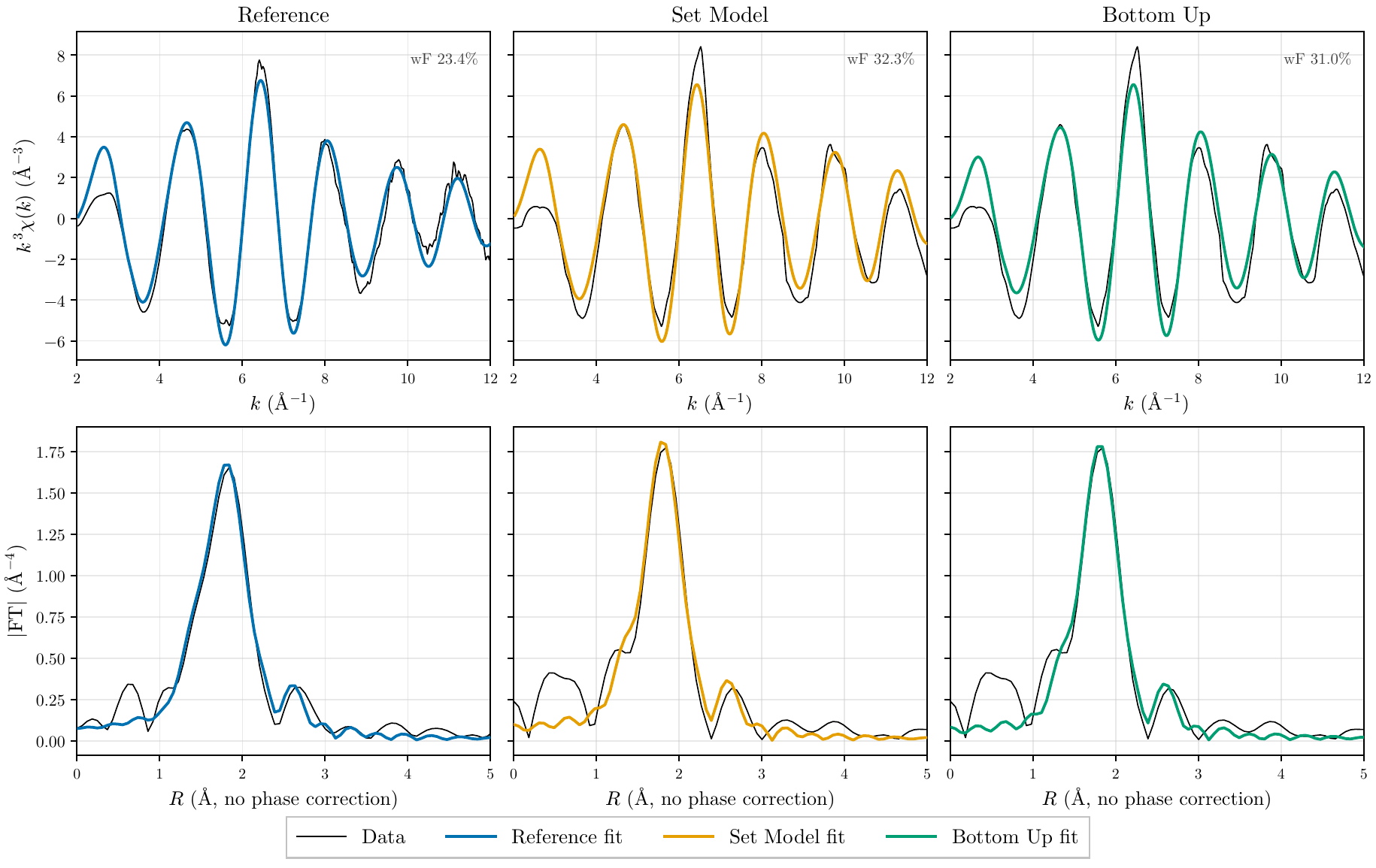}
    \caption{EXAFS data and fits for Test ID 24: Ni K-edge $k^3$-weighted EXAFS (top) and the Fourier-transform magnitude (bottom, no phase correction) for the Reference, Set Model and Bottom Up fits. Black lines are the data (M3 for Set Model and Bottom Up), and colored lines are the fits. wF is the weighted F-factor of each fit. }
    \label{fig:exafs_ACS}
\end{figure*}

\begin{figure*}
    \centering
    \includegraphics[width=1\linewidth]{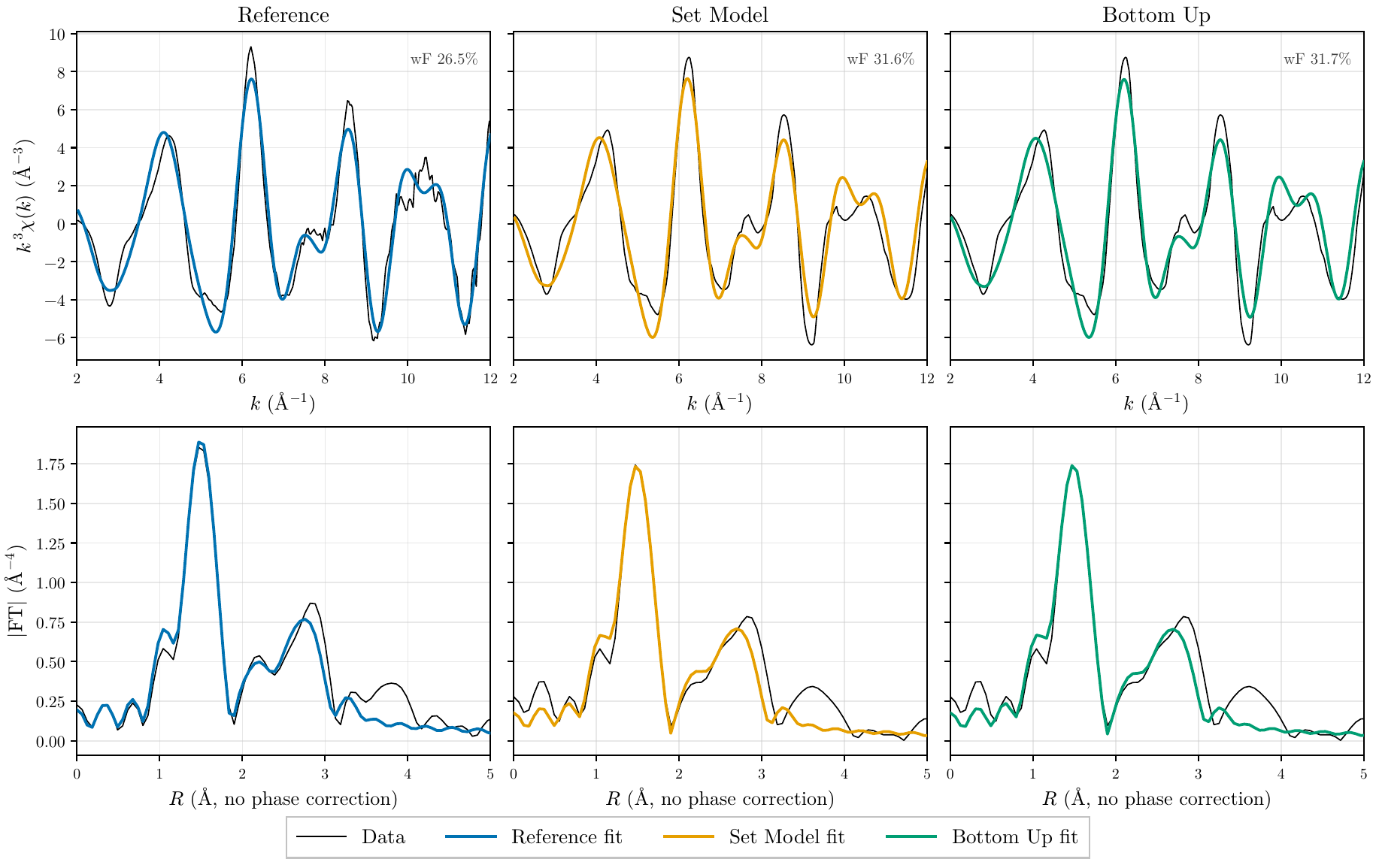}
    \caption{EXAFS data and fits for Test ID 45: Fe K-edge $k^3$-weighted EXAFS (top) and the Fourier-transform magnitude (bottom, no phase correction) for the Reference, Set Model and Bottom Up fits. Black lines are the data (M3 for Set Model and Bottom Up), and colored lines are the fits. wF is the weighted F-factor of each fit. }
    \label{fig:exafs_CytC}
\end{figure*}

\begin{figure*}
    \centering
    \includegraphics[width=1\linewidth]{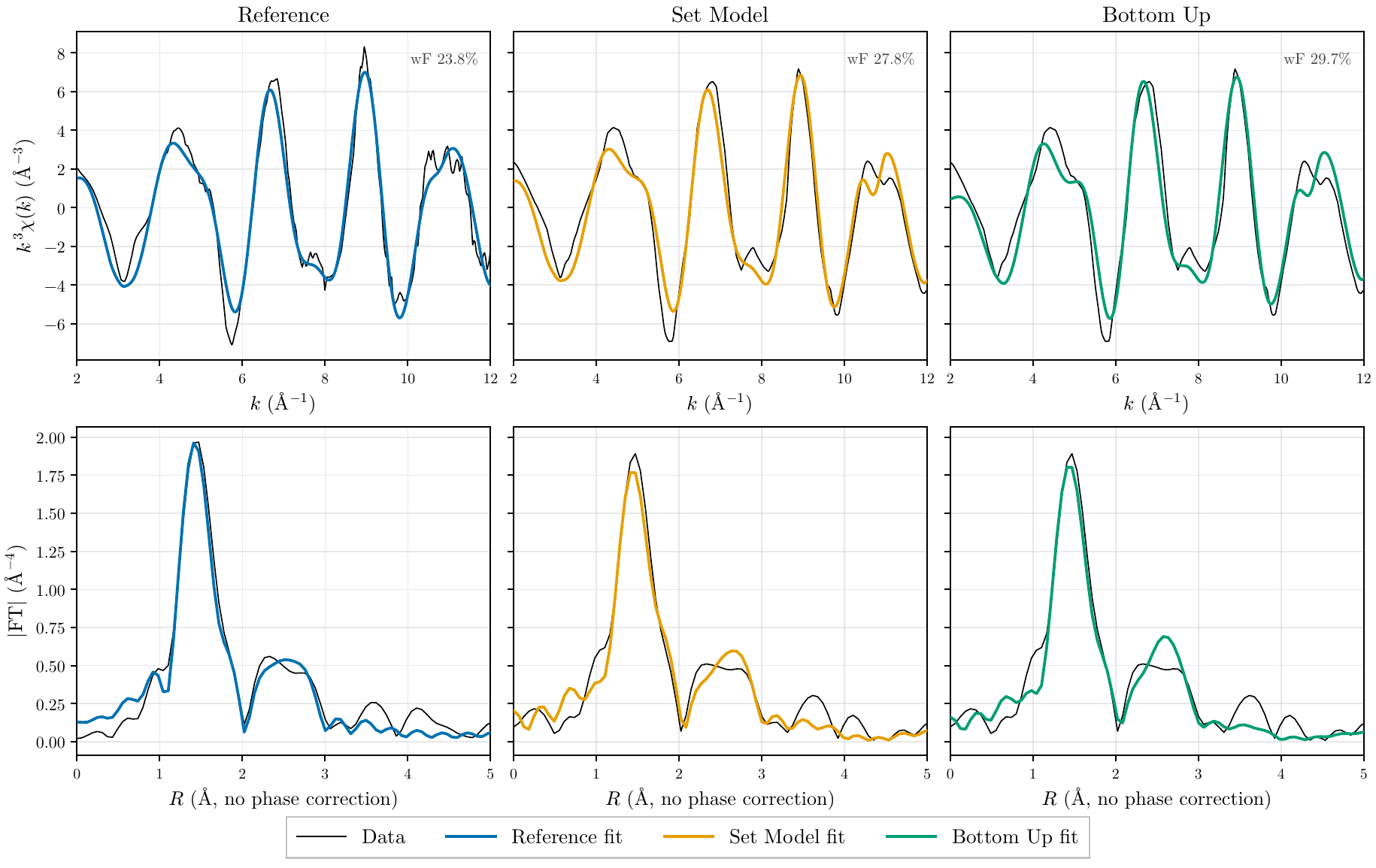}
    \caption{EXAFS data and fits for Test ID 35: Co K-edge $k^3$-weighted EXAFS (top) and the Fourier-transform magnitude (bottom, no phase correction) for the Reference, Set Model and Bottom Up fits. Black lines are the data (M3 for Set Model and Bottom Up), and colored lines are the fits. wF is the weighted F-factor of each fit. }
    \label{fig:exafs_Cobalamin}
\end{figure*}

\begin{figure*}
    \centering
    \includegraphics[width=1\linewidth]{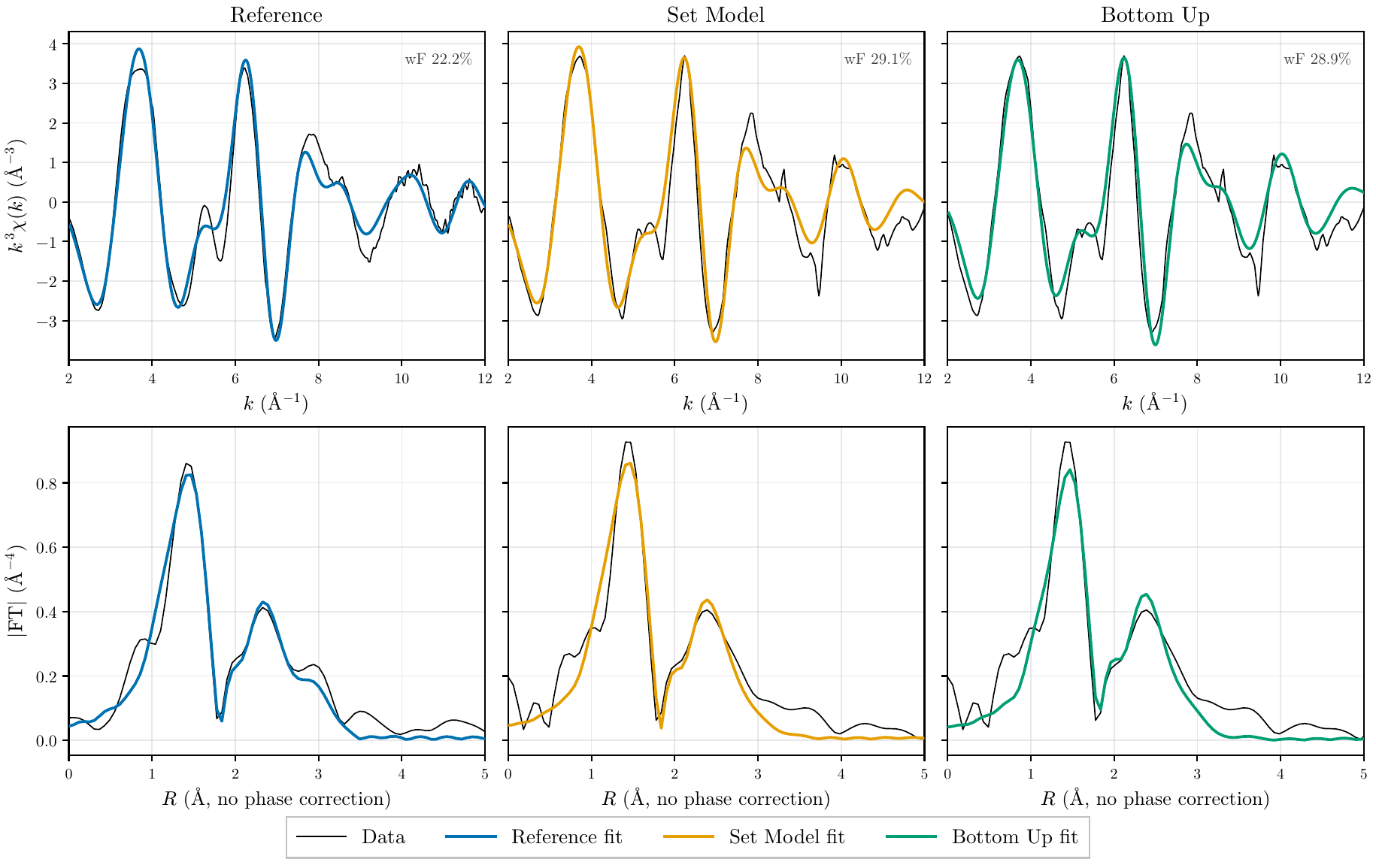}
    \caption{EXAFS data and fits for Test ID 39: Cu K-edge $k^3$-weighted EXAFS (top) and the Fourier-transform magnitude (bottom, no phase correction) for the Reference, Set Model and Bottom Up fits. Black lines are the data (M3 for Set Model and Bottom Up), and colored lines are the fits. wF is the weighted F-factor of each fit. }
    \label{fig:exafs_II_26}
\end{figure*}

\begin{figure*}
    \centering
    \includegraphics[width=1\linewidth]{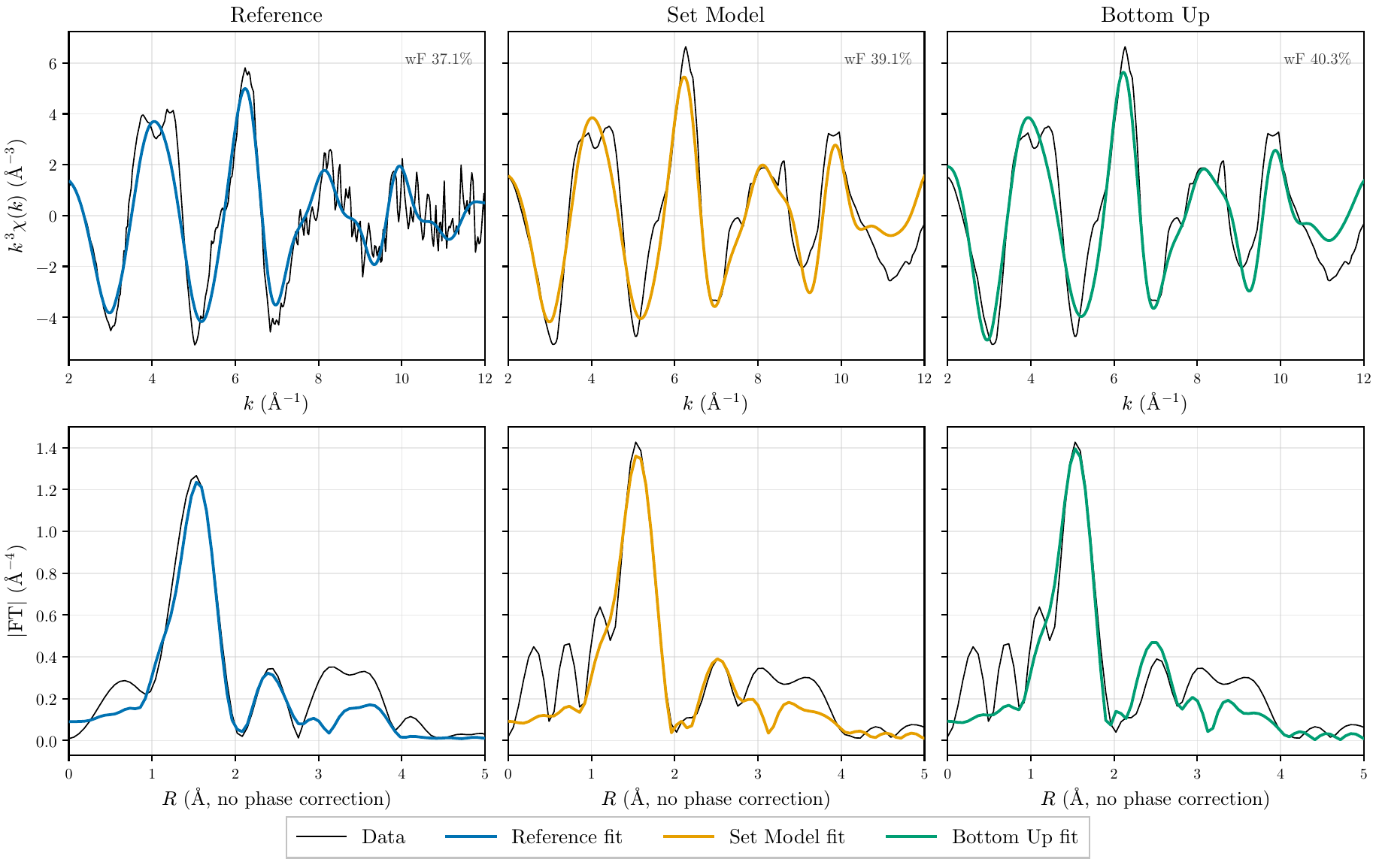}
    \caption{EXAFS data and fits for Test ID 55: Zn K-edge $k^3$-weighted EXAFS (top) and the Fourier-transform magnitude (bottom, no phase correction) for the Reference, Set Model and Bottom Up fits. Black lines are the data (M3 for Set Model and Bottom Up), and colored lines are the fits. wF is the weighted F-factor of each fit. }
    \label{fig:exafs_NDM1A}
\end{figure*}

\begin{figure*}
    \centering
    \includegraphics[width=1\linewidth]{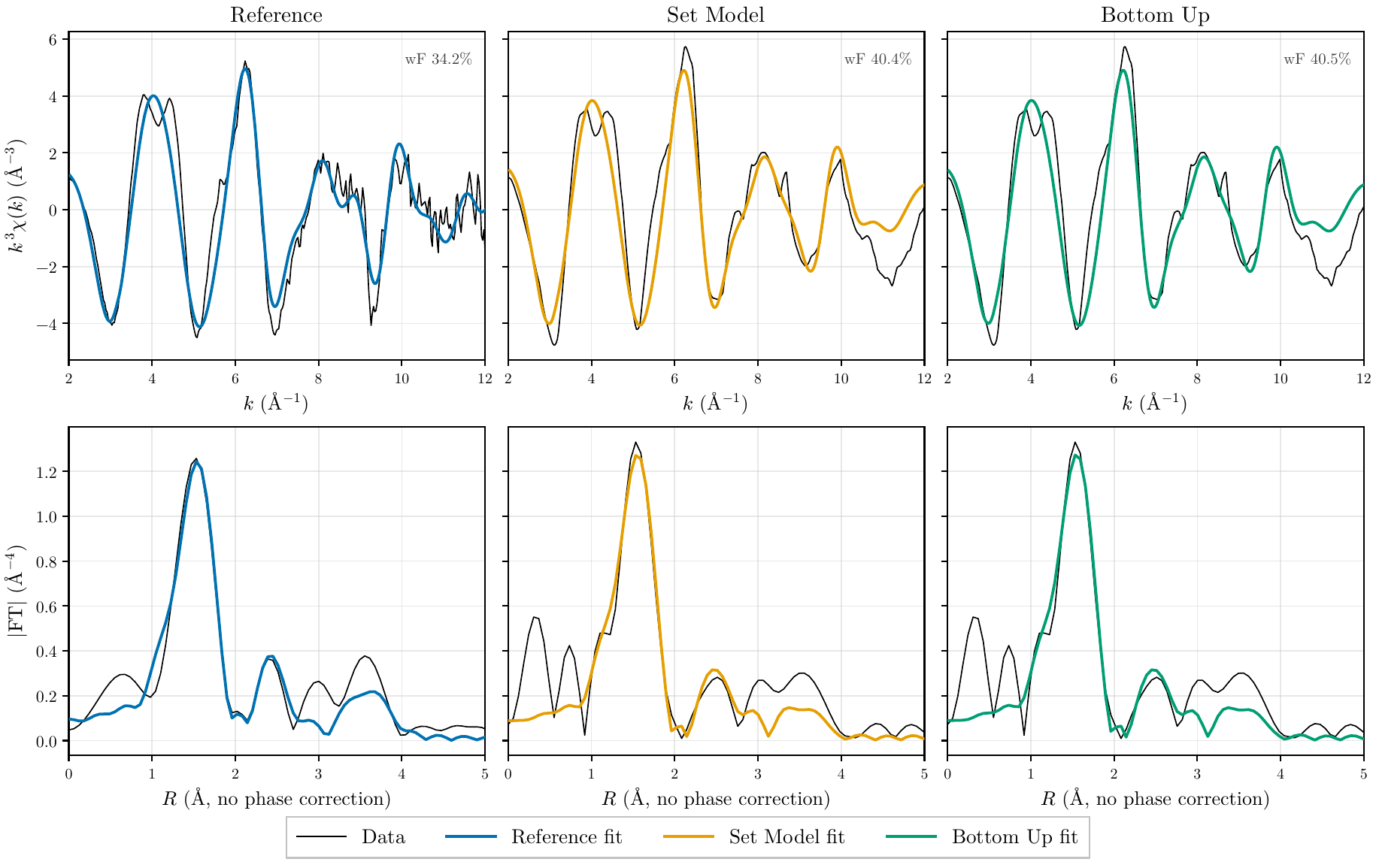}
    \caption{EXAFS data and fits for Test ID 54: Zn K-edge $k^3$-weighted EXAFS (top) and the Fourier-transform magnitude (bottom, no phase correction) for the Reference, Set Model and Bottom Up fits. Black lines are the data (M3 for Set Model and Bottom Up), and colored lines are the fits. wF is the weighted F-factor of each fit.}
    \label{fig:exafs_NDM1B}
\end{figure*}

Fitting of \textit{k}\textsuperscript{3}-weighted EXAFS was performed using \exafspak, and the theoretical phase and amplitude of scattering paths were generated using FEFF7. The starting geometry of the models was adopted from crystallographic structures. Refer to Figures~\labelcref{fig:exafs_MCR,fig:exafs_ACS,fig:exafs_CytC,fig:exafs_Cobalamin,fig:exafs_II_26,fig:exafs_NDM1A,fig:exafs_NDM1B} and Table \ref{tab:exafs_fit_table} for details.  Four parameters were evaluated for each backscattering path in the course of fitting: the interatomic distance ($R$), the interatomic disorder ($\sigma^{2}$), the shift in the assigned value of $E_0$, and the amplitude reduction factor $S_0^2$. In the Bottom Up approach, $R$ and $\sigma^{2}$ were allowed to float for each interaction while the shift in $E_0$ was allowed to float but fixed to a common value among all paths of a given fit. $S_0^2$ was fixed at 1.0. Shells were fit one by one with varying coordination numbers to find the $N$ with the lowest $R$-factor up to four shells. $N$ was then varied and fit again to ensure added shell additions led to a local minima. The Hamilton test was used to determine whether any shell should be split. 

\small
\renewcommand{\arraystretch}{1.15}

\begin{table*}
\begin{threeparttable}
\begin{tabular}{c l c c c l c c c l c c c }
\toprule
 & \multicolumn{4}{c}{Reference} & \multicolumn{4}{c}{Set Model} & \multicolumn{4}{c}{Bottom Up} \\
\cmidrule(lr){2-5} \cmidrule(lr){6-9} 
\cmidrule(l){10-13}
 \multicolumn{2}{c}{Shell}
    & N & $R  $ (\AA) & $\sigma^2  $ (\AA$^2$)
  &  & N & $R  $ (\AA) & $\sigma^2  $ (\AA$^2$)
  &  & N & $R  $ (\AA) & $\sigma^2 \ $ (\AA$^2$) \\
\midrule
\multicolumn{13}{c}{\textbf{Test ID: 0; Element: Ni}}\\
\midrule
  1
  & N & 4 & $2.024 \pm 0.002$ & $0.0048 \pm 0.0002$
  & N & 4 & $2.022 \pm 0.002$ & $0.0050 \pm 0.0003$
  & N & 4 & $2.022 \pm 0.002$ & $0.0047 \pm 0.0002$ \\
 2
  & O & 1 & $2.219 \pm 0.005$ & $0.0011 \pm 0.0004$
  & O & 1 & $2.214 \pm 0.008$ & $0.0031 \pm 0.0008$
  & O & 1 & $2.216 \pm 0.006$ & $0.0021 \pm 0.0006$ \\
  3
  & C & 9 & $3.024 \pm 0.004$ & $0.0079 \pm 0.0004$
  & C & 9 & $3.019 \pm 0.005$ & $0.0086 \pm 0.0006$
  & C & 3 & $3.009 \pm 0.004$ & $0.0016 \pm 0.0004$ \\
  4
  & C-N & 17 & $3.160 \pm 0.007$ & $0.0079$ (tied)
  & C-N & 17 & $3.156 \pm 0.008$ & $0.0086$ (tied)
  & C-N & 8 & $3.111 \pm 0.009$ & $0.0016$ (tied) \\
 &\fitmeta{9.0 $\pm$ 0.1}{33.1}{8}& \fitmeta{9.0 $\pm$ 0.1}{38.0}{8} &\fitmeta{8.7 $\pm$ 0.1}{36.4}{8} \\
\grouphrule
\multicolumn{13}{c}{\textbf{Test ID: 24; Element: Ni}}\\
\midrule
  1
  & N & 1 & $1.947 \pm 0.007$ & $0.0030 \pm 0.0009$
  & N & 1 & $1.924 \pm 0.017$ & $0.0094 \pm 0.0028$
  & N & 0.5 & $1.938 \pm 0.019$ & $0.0036 \pm 0.0025$ \\
  2
  & S & 2.5 & $2.218 \pm 0.002$ & $0.0065 \pm 0.0003$
  & S & 2.5 & $2.212 \pm 0.003$ & $0.0060 \pm 0.0003$
  & S & 2.5 & $2.216 \pm 0.003$ & $0.0057 \pm 0.0004$ \\
  3
  & Ni & 1 & $2.430 \pm 0.007$ & $0.0132 \pm 0.0011$
  & Ni & 1 & $2.420 \pm 0.011$ & $0.0149 \pm 0.0018$
  & Ni & 1 & $2.424 \pm 0.014$ & $0.0173 \pm 0.0024$ \\
  4
  & C & 2 & $3.000 \pm 0.006$ & $0.0028 \pm 0.0008$
  & C & 2 & $2.998 \pm 0.009$ & $0.0025 \pm 0.0010$
  & C & 2 & $2.999 \pm 0.010$ & $0.0036 \pm 0.0012$ \\
  &\fitmeta{11.3 $\pm$ 0.2}{23.4}{9} & \fitmeta{10.8 $\pm$ 0.3}{32.3}{9} & \fitmeta{11.8 $\pm$ 0.3}{31.0}{9}\\
\grouphrule
\multicolumn{13}{c}{\textbf{Test ID: 35; Element: Co}}\\
\midrule
  1
  & N & 4 & $1.864 \pm 0.001$ & $0.0022 \pm 0.0001$
  & N & 4 & $1.862 \pm 0.002$ & $0.0034 \pm 0.0002$
  & N & 4 & $1.859 \pm 0.002$ & $0.0032 \pm 0.0002$ \\
  2
  & C & 1 & $2.357 \pm 0.021$ & $0.0093 \pm 0.0030$
  & C & 1 & $2.281 \pm 0.006$ & $\negval 0.0004 \pm 0.0008$
  & C & 2 & $2.291 \pm 0.008$ & $0.0055 \pm 0.0011$ \\
  3
  & C & 8 & $2.884 \pm 0.004$ & $0.0070 \pm 0.0005$
  & C & 8 & $2.899 \pm 0.006$ & $0.0103 \pm 0.0010$
  & C & 5 & $2.889 \pm 0.007$ & $0.0066 \pm 0.0009$ \\
  4
  & C-N & 10 & $3.133 \pm 0.007$ & $0.0047 \pm 0.0009$
  & C-N & 10 & $3.148 \pm 0.004$ & $\negval 0.0001 \pm 0.0004$
  & C-N & 14 & $3.150 \pm 0.005$ & $0.0024 \pm 0.0005$ \\
  & \fitmeta{$-$0.2 $\pm$ 0.3}{23.8}{9} & \fitmeta{$-$0.6 $\pm$ 0.4}{27.8}{9}& \fitmeta{$-$2.1 $\pm$ 0.5}{29.7}{9} \\
\grouphrule
\multicolumn{13}{c}{\textbf{Test ID: 39; Element: Fe}}\\
\midrule
 1
  & N & 4 & $1.974 \pm 0.002$ & $0.0020 \pm 0.0001$
  & N & 4 & $1.970 \pm 0.003$ & $0.0031 \pm 0.0002$
  & N & 4 & $1.969 \pm 0.003$ & $0.0031 \pm 0.0002$ \\
  2
  & S & 1 & $2.308 \pm 0.009$ & $0.0106 \pm 0.0012$
  & S & 1 & $2.259 \pm 0.014$ & $0.0123 \pm 0.0016$
  & S & 1 & $2.255 \pm 0.014$ & $0.0124 \pm 0.0017$ \\
 3
  & C & 14 & $3.021 \pm 0.003$ & $0.0065 \pm 0.0003$
  & C & 14 & $3.018 \pm 0.004$ & $0.0067 \pm 0.0003$
  & C & 13 & $3.018 \pm 0.004$ & $0.0062 \pm 0.0004$ \\
 4
  & C-N & 26 & $3.190 \pm 0.004$ & $0.0012 \pm 0.0006$
  & C-N & 26 & $3.191 \pm 0.006$ & $0.0028 \pm 0.0009$
  & C-N & 24 & $3.191 \pm 0.007$ & $0.0026 \pm 0.0010$ \\
  &\fitmeta{1.3 $\pm$ 0.4}{26.5}{9}& \fitmeta{$-$0.3 $\pm$ 0.5}{31.6}{9} & \fitmeta{$-$0.5 $\pm$ 0.5}{31.7}{9}\\
\grouphrule
\multicolumn{13}{c}{\textbf{Test ID: 45; Element: Cu}}\\
\midrule
  1
  & N & 5 & $1.978 \pm 0.002$ & $0.0122 \pm 0.0002$
  & N & 5 & $1.978 \pm 0.003$ & $0.0116 \pm 0.0003$
  & N & 4 & $1.980 \pm 0.003$ & $0.0092 \pm 0.0002$ \\
  2
  & C & 3 & $2.870 \pm 0.004$ & $0.0058 \pm 0.0005$
  & C & 3 & $2.895 \pm 0.006$ & $0.0052 \pm 0.0006$
  & C & 5 & $2.899 \pm 0.007$ & $0.0089 \pm 0.0008$ \\
  3
  & C-N & 12 & $3.192 \pm 0.007$ & $0.0061 \pm 0.0017$
  & C-N & 12 & $3.189 \pm 0.010$ & $0.0027 \pm 0.0017$
  & C-N & 16 & $3.188 \pm 0.009$ & $0.0076 \pm 0.0028$ \\
 4
  & Cu & 1 & $3.331 \pm 0.006$ & $0.0106 \pm 0.0007$
  & Cu & 1 & $3.338 \pm 0.025$ & $0.0175 \pm 0.0029$
  & Cu & 1 & $3.311 \pm 0.024$ & $0.0188 \pm 0.0043$ \\
  & \fitmeta{$-$5.0 $\pm$ 0.3}{22.2}{9}&\fitmeta{$-$4.8 $\pm$ 0.3}{29.1}{9} &\fitmeta{$-$4.3 $\pm$ 0.4}{28.9}{9} \\
\grouphrule
\multicolumn{13}{c}{\textbf{Test ID: 54; Element: Zn}}\\
\midrule
 1
  & N & 4 & $1.992 \pm 0.003$ & $0.0079 \pm 0.0003$
  & N & 4 & $1.999 \pm 0.003$ & $0.0065 \pm 0.0003$
  & N & 4 & $1.993 \pm 0.002$ & $0.0065 \pm 0.0003$ \\
 2
  & O & 2 & $2.539 \pm 0.012$ & $0.0121 \pm 0.0020$
  & O & 2 & $2.537 \pm 0.025$ & $0.0239 \pm 0.0055$
  & O & 1 & $2.545 \pm 0.030$ & $0.0135 \pm 0.0052$ \\
  3
  & C & 2 & $3.000 \pm 0.010$ & $0.0043 \pm 0.0012$
  & C & 2 & $3.022 \pm 0.005$ & $\negval 0.0004 \pm 0.0006$
  & C & 3 & $3.021 \pm 0.006$ & $0.0022 \pm 0.0006$ \\
 4
  & Zn & 1 & $3.909 \pm 0.011$ & $0.0076 \pm 0.0011$
  & Zn & 1 & $3.957 \pm 0.011$ & $0.0071 \pm 0.0012$
  & Zn & 1 & $3.949 \pm 0.013$ & $0.0078 \pm 0.0014$ \\
  & \fitmeta{9.1 $\pm$ 0.2}{37.1}{9} &\fitmeta{9.9 $\pm$ 0.2}{39.1}{9}& \fitmeta{9.2 $\pm$ 0.1}{40.3}{9} \\
\grouphrule
\multicolumn{13}{c}{\textbf{Test ID: 55; Element: Zn}}\\
\midrule
 1
  & N & 4 & $1.988 \pm 0.003$ & $0.0079 \pm 0.0003$
  & N & 4 & $1.998 \pm 0.003$ & $0.0074 \pm 0.0003$
  & N & 4 & $1.997 \pm 0.003$ & $0.0074 \pm 0.0003$ \\
 2
  & O & 2 & $2.571 \pm 0.009$ & $0.0103 \pm 0.0015$
  & O & 2 & $2.560 \pm 0.020$ & $0.0193 \pm 0.0041$
  & O & 2 & $2.561 \pm 0.020$ & $0.0191 \pm 0.0040$ \\
 3
  & C & 2 & $2.971 \pm 0.007$ & $0.0027 \pm 0.0008$
  & C & 2 & $3.016 \pm 0.008$ & $0.0022 \pm 0.0009$
  & C & 2 & $3.015 \pm 0.008$ & $0.0022 \pm 0.0009$ \\
  4
  & Zn & 1 & $3.921 \pm 0.006$ & $0.0052 \pm 0.0006$
  & Zn & 1 & $3.921 \pm 0.014$ & $0.0091 \pm 0.0016$
  & Zn & 1 & $3.920 \pm 0.014$ & $0.0092 \pm 0.0016$ \\
  & \fitmeta{8.4 $\pm$ 0.2}{34.2}{9}
  & \fitmeta{9.3 $\pm$ 0.2}{40.4}{9}
  & \fitmeta{9.2 $\pm$ 0.1}{40.5}{9}\\
\bottomrule
\end{tabular}
\end{threeparttable}
\caption{EXAFS least squares fitting results for experimental FEFF fitting analysis. Shell: scatterer label of each shell. N: coordination number (held, not fitted). $R$: distance; $\sigma^2$: Debye-Waller factor; $\pm$ is the \exafspak $1\sigma$ standard error (``tied'': $\sigma^2$ constrained to another shell). $\Delta E_0$: shared energy offset; wF: weighted F-factor; var.: number of refined variables. ``C-N" represents multiple scattering.}
 \label{tab:exafs_fit_table}
\end{table*}

\begin{figure*}
    \centering
    \includegraphics[width=1\linewidth]{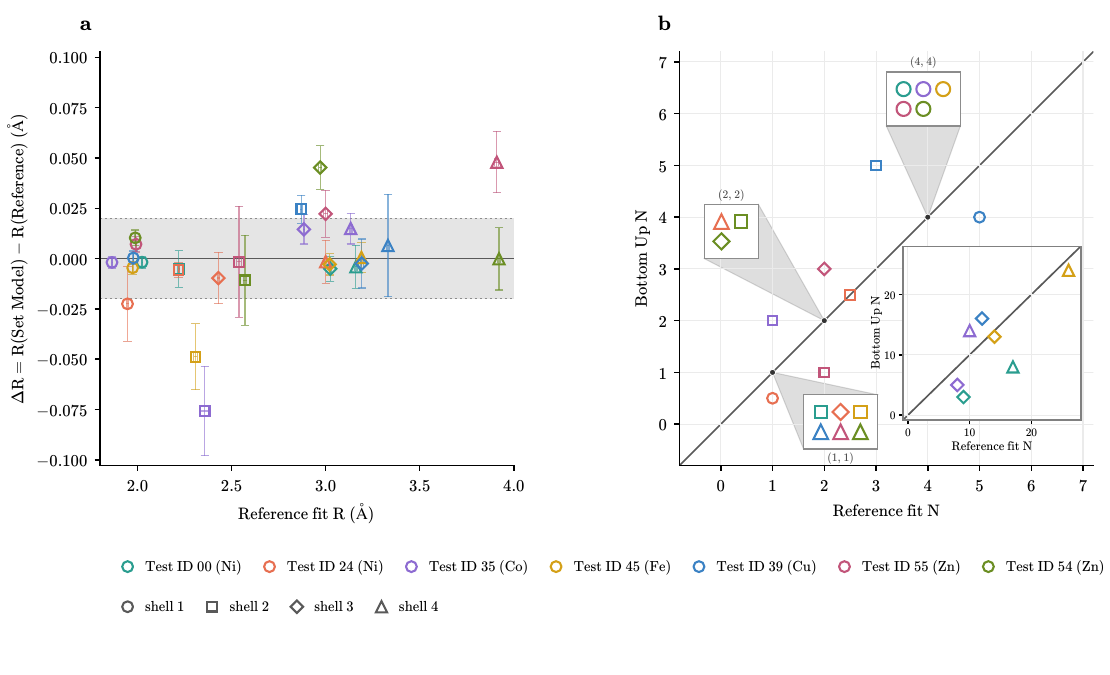}
    \caption{Fits to truncated data predictions compared with the fit to the full data for all shells of each sample. (a) Difference $\Delta R = R$(Set Model) - $R$(Reference) against $R$ of the Reference fit; dotted lines and gray band, $\pm 0.02$ \AA.  Vertical error bars are \exafspak issued $\pm 2\sigma$ of the Set Model distance, two standard errors combined in quadrature in (a). (b) Coordination number $N$ of the bottom-up fit plotted against $N$ of the reference fit. Each bottom-up shell was matched to the nearest unused reference shell within 0.30 \AA, irrespective of atom type. Shells with identical coordinates are shown together, one marker per shell, in an enlarged box; solid line, equal $N$. The main panel of (b) shows shells with $N \leq 6.5$ (21 shells); its inset shows the 7 shells with larger $N$. Color denotes the sample (K edge; Test ID 0, Ni; Test ID 24, Ni; Test ID 35, Co; Test ID 45, Fe; Test ID 39, Cu; Test ID 55, Zn; Test ID 54, Zn) and marker shape the shell number in the reference fit.}
    \label{fig:exafspak_fits_all}
\end{figure*}

\section{Automated EXAFS fitting}
We developed a tool to automatically fit EXAFS spectra from samples for which we could not readily generate a structure hypothesis. While the manual EXAFS fits use FEFF simulations of a candidate structure, the automated approach uses FEFF-generated scattering paths from single- and multiple-scattering templates. Two-atom absorber--scatterer dimers with different roles provide single-scattering paths: First-sphere donors are O, N, S, while outer sphere donors are O, N, C, in addition to metal--metal templates including Mn, Fe, Co, Ni, Cu, Zn; S is explicitly excluded from this role. Multiple-scattering paths are provided by seven metalloprotein templates. $S_{0}^{2}=1$ is fixed globally, while $\Delta E_0$ is fixed to the value of the first shell. 

The fit proceeds in multiple steps, first-sphere candidates are fit and pruned of statistically insignificant free shells, before higher-order shells are fit. In a final refinement step the templates are generated at the exact $R$ on the fly and the entire structure is re-fit to eliminate $R$-grid interpolation errors.
\end{document}